\ifdefined\pdfminorversion\pdfminorversion=7\fi
\PassOptionsToPackage{hypertexnames=false}{hyperref}
\documentclass[pdflatex,sn-mathphys,Numbered]{sn-jnl}
\usepackage{graphicx}
\usepackage{amsmath,amssymb,amsfonts}
\usepackage{amsthm}
\usepackage{manyfoot}
\usepackage{xcolor}
\usepackage{booktabs}
\usepackage{tabularx}
\usepackage{placeins}
\makeatletter
\let\MainCaption\@makecaption
\let\MainTableCaption\TPT@caption
\makeatother
\usepackage{setspace}
\usepackage{caption}
\DeclareMathSizes{9bp}{9}{7}{5}
\hypersetup{colorlinks=true,citecolor=blue,linkcolor=blue,urlcolor=blue}
\setcitestyle{numbers,square}

\makeatletter
\def\Bodyfont{\reset@font\fontsize{12bp}{15bp}\selectfont}
\makeatother
\title{Beezy: A Hybrid DNA Storage Architecture for Strand Order Recovery}
\author[1]{\fnm{Guanjin} \sur{Qu}}\equalcont{These authors contributed equally to this work.}
\author[1]{\fnm{Tao} \sur{Han}}\equalcont{These authors contributed equally to this work.}
\author*[1,2]{\fnm{Huaming} \sur{Wu}}\email{whming@tju.edu.cn}
\affil[1]{\orgname{Center for Applied Mathematics, Tianjin University}, \orgaddress{\city{Tianjin}, \country{China}}}
\affil[2]{\orgname{State Key Laboratory of Synthetic Biology, Tianjin University}, \orgaddress{\city{Tianjin}, \country{China}}}
\abstract{\unboldmath DNA offers high information density and stability, but synthesis length limits require dividing files into short strands. Therefore, recovering block positions from unordered reads commonly requires indices whose length increases with storage scale, reducing space for data. Here we present Beezy, a hybrid DNA storage architecture that uses payload sequence features and short headers to recover strand order, while storing the complete position mapping digitally so that headers need not grow with storage scale. In simulations without error correction or sequence errors, Beezy correctly positions all remaining strands after 80\% strand loss. With error correction, it completely recovers an image file at $11\times$ depth under 10\% total insertion, deletion and substitution errors in simulations and at $7\times$ sequencing depth in vitro. Calculations show that, for a 48~nt strand budget, storing 1~PB requires 45.45\% fewer nucleotides than explicit indexing, excluding primers and error correction redundancy.}

\DeclareMathSizes{9}{9}{6}{4.5}
\DeclareMathSizes{10}{10}{6.5}{5}
\DeclareMathSizes{11}{11}{7}{5}
\theoremstyle{plain}
\newtheorem{proposition}{Proposition}

\theoremstyle{definition}

\hypersetup{pdftitle={Beezy: A Hybrid DNA Storage Architecture for Strand Order Recovery},
            pdfauthor={Guanjin Qu, Tao Han, Huaming Wu}}
\begin{document}
\pdfbookmark[0]{Main manuscript}{main-article}
\begingroup
\makeatletter
\let\@makecaption\MainCaption
\let\TPT@caption\MainTableCaption
\makeatother
\Bodyfont
\maketitle
\clearpage

\pdfbookmark[1]{Introduction}{main-Introduction}
\section*{Introduction}
DNA offers high information density and stability over long periods, making it an attractive medium for storing large datasets~\cite{church2012storage,goldman2013storage,grass2015preservation}. DNA is typically synthesized through successive extension steps, and the yield of complete target sequences decreases as strand length increases~\cite{yu2024synthesis,jo2024synthesis}. Because oligonucleotide pool synthesis platforms have upper limits on strand length (Fig.~\ref{fig:architecture}a), files are divided into shorter DNA strands, with several studies using strands of up to 200~nt~\cite{church2012storage,grass2015preservation,organick2018random,antkowiak2020,organick2020limits,matange2021stability,huang2024storaged}. These strands are stored together in a DNA pool, and sequencing produces an unordered collection of reads~\cite{heckel2017limits}. In addition, synthesis, storage and sequencing can introduce insertions, deletions and substitutions (IDS) within strands, as well as the loss of entire strands~\cite{heckel2019channel,chen2020bias}. Existing methods use error correction coding~\cite{blawat2016fec,erlich2017,press2020hedges,zhao2024chn,yan2025stairloop,welzel2023}, sequence reconstruction~\cite{yazdi2017portable} and soft decoding~\cite{ding2024soft} to improve data recovery, while constrained coding can control GC content and homopolymer length~\cite{immink2020constrained,welzel2023,yan2025stairloop}. At a given strand length, position information and coding redundancy occupy space otherwise available for data, making the reduction of positioning overhead a key challenge as storage scale increases.

Reconstructing a complete file from unordered reads requires recovering both block contents and their original positions, so DNA storage schemes typically include indices in the encoded sequences~\cite{bornholt2016archival,song2022,ping2022,zhao2024chn,li2026siyuan,kang2026dataink}. As the number of strands increases, global indices grow longer and leave less space for data within a fixed strand length~\cite{shomorony2021,lenz2020}. For 150~nt strands with a 25~nt primer at each end, assuming 2~bit/nt mapping and joint error correction coding of indices and data at rate 0.5, global indices and their redundancy expand from 17\% of the coding region at 1~MB to 37\% at 1~TB and 48\% at 1~PB (Fig.~\ref{fig:architecture}a), reducing payload space per strand and increasing synthesis costs. Index errors can also lead to incorrect data placement; existing methods identify the original strand positions by jointly matching noisy addresses to known candidates or using data content to resolve ambiguous matches~\cite{chrisnata2023,singhvi2023datadriven}. Other designs protect strand identity by making data sequences more distinct when their indices are similar~\cite{shinkar2022clustering}, or by jointly encoding indices and data to support clustering, reconstruction and error correction~\cite{boruchovsky2025dnacorrecting}. Zhang et al. introduced long composite ranging codes (LCRCs) that encode positional information alongside data in DNA sequences, supporting read localization and providing a reference for detecting and correcting insertions and deletions~\cite{zhang2026lcrc}.

Several coding schemes have been proposed to reduce indexing overhead. In the robust indexing method proposed by Sima et al., different sets of indices represent data, allowing the indices to carry information while establishing strand order. Error correction protects this ordering against errors in the indices~\cite{sima2025robust}. DNA Palette represents data through combinations of DNA sequences. Decoding depends on which sequences are present rather than their readout order, removing the need for an additional position index on each strand~\cite{yan2025palette}. For biomedical images, HELIX reuses block position information in image compression headers during error correction decoding, avoiding additional sequence indices at that stage~\cite{qu2025helix}. These schemes reduce additional indexing overhead through specific coding constructions or by reusing file headers, but remain tied to particular coding schemes or data types and do not prevent positioning overhead within DNA strands from growing with storage scale.

To address this challenge, we present Beezy, a hybrid storage architecture in which DNA holds data payloads and short headers of fixed length, while a computer stores the global position mapping. During encoding, Beezy orders strands by payload sequence features and records the correspondence between sorting positions and original file positions as a retrieval key. During readout, Beezy uses payload sequence features and short headers to recover sorting positions, then uses the retrieval key to locate the data in the original file. Maintaining the growing global position mapping digitally reduces the sequence space occupied by indices and their associated error correction redundancy, while allowing Beezy to be combined with existing encoding and decoding schemes and different ordering rules. Theoretical analysis explains how payload features determine strand order. In simulations without error correction, Beezy correctly positions all remaining strands after 80\% strand loss without sequence errors and maintains 98.69\% ordering accuracy among positioned strands at 10\% total IDS error. With inner and outer error correction, it achieves complete file recovery at 10\% total IDS error in simulations and completely recovers an image file at $7\times$ sequencing depth in vitro using 96,055 synthesized oligonucleotides. Quantitative analysis further shows that Beezy saves 45.45\%, 20.65\% and 12.18\% of nucleotides over explicit indexing for 1~PB at strand length budgets of 48, 96 and 160~nt, respectively, excluding primers and error correction redundancy.

\pdfbookmark[1]{Results}{main-Results}
\section*{Results}

\subsection*{Hybrid storage architecture}
Beezy uses a hybrid storage architecture in which DNA strands carry data payloads and short headers, while a computer stores the global position map as a retrieval key (Fig.~\ref{fig:architecture}b). Payload sequence features establish a sorting order, and the retrieval key records the correspondence between positions in this order and the original positions of the payloads. Short headers assist in recovering sorting positions during readout, allowing the retrieval key to locate the payloads in their original arrangement. Each strand therefore need not carry a complete file position index, and the header length remains fixed as storage scale increases, leaving more sequence space for data payloads.

\begin{figure}[p]
\centering
\includegraphics[width=\linewidth]{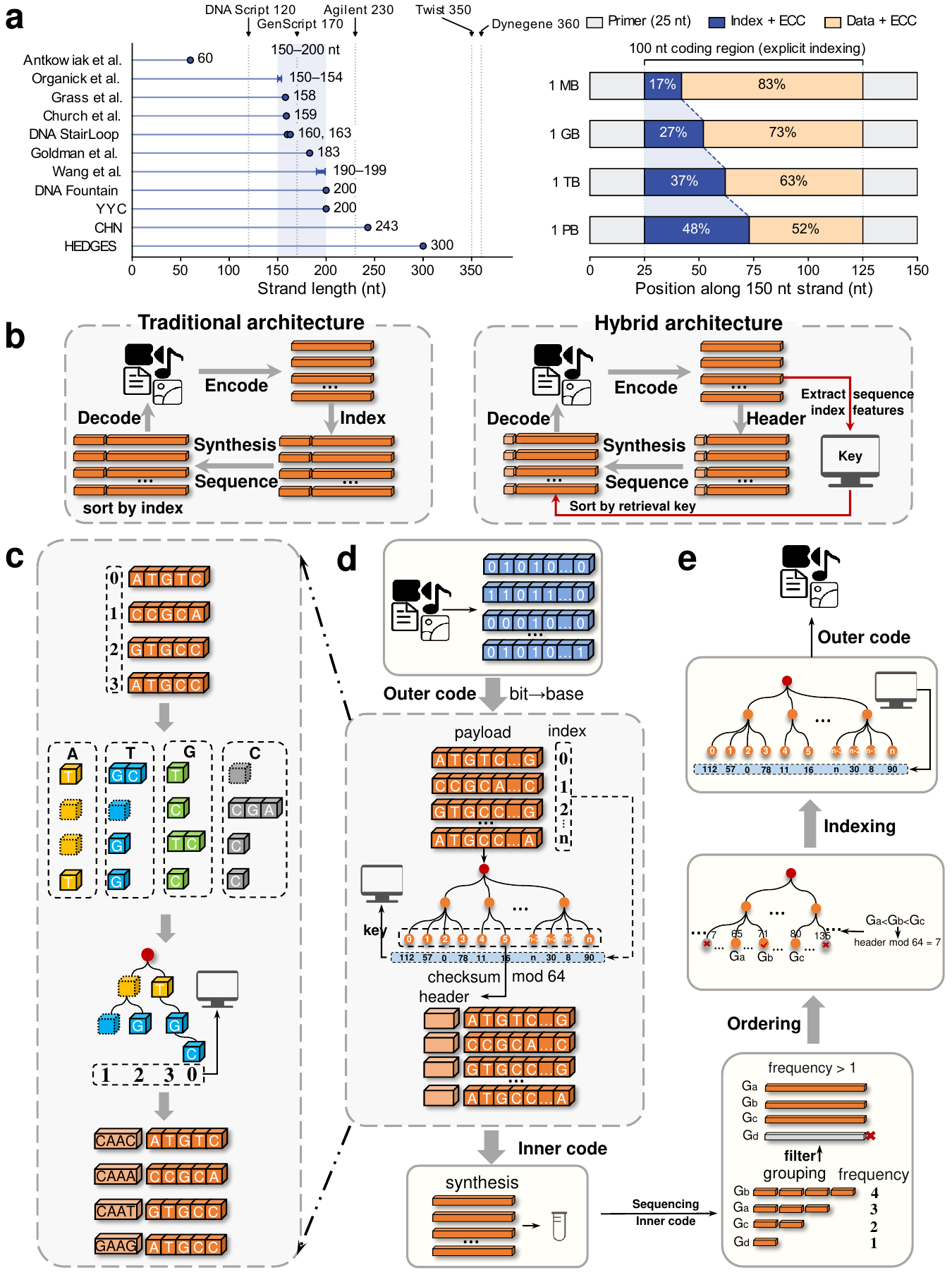}
\caption{\textbf{Synthesis constraints, indexing overhead and Beezy's hybrid architecture.} \textbf{a}, Left, strand lengths in DNA storage studies~\cite{antkowiak2020,organick2018random,grass2015preservation,church2012storage,yan2025stairloop,goldman2013storage,goldman2023patent,wang2019,erlich2017,ping2022,zhao2024chn,press2020hedges}. Dotted lines mark commercial synthesis limits~\cite{dnascript_syntax,genscript_oligopools,agilent_oligopools,twist_oligopools,dynegene_dyhow3b}. Shading marks 150--200~nt. The 60~nt value is the target design length~\cite{antkowiak2020}. Right, index and payload shares in a 100~nt coding region with two flanking 25~nt primers (2~bit/nt, code rate 0.5). \textbf{b}, Explicit indexing and Beezy's digitally stored retrieval key. \textbf{c}, Tree ordering from payload sequence features. \textbf{d}, Encoding generates the retrieval key and adds a 4~nt header (cyclic rank and checksum) before inner coding and synthesis. \textbf{e}, Decoding groups and filters reads, positions them using tree order and cyclic rank, then reconstructs the file using the retrieval key and outer code.}
\label{fig:architecture}
\end{figure}

In our implementation, Beezy uses tree features to establish payload order. Data payloads and parity payloads generated by the outer code are ordered together, and the correspondence between positions before and after sorting forms the retrieval key (Fig.~\ref{fig:architecture}c,d). Because ordering relies on payload content, reversible XOR pseudorandomization is applied before outer encoding to reduce repeated payloads arising from identical data blocks~\cite{antkowiak2020}, reducing repeated complete payloads from 32.1\% to zero in the laboratory pool of 96,055 strands (Supplementary Fig.~1 and Supplementary Section~1.2). Each payload is prefixed with a 4~nt header comprising a 3~nt cyclic rank and a 1~nt checksum to assist position recovery and verify consistency with the payload. The header and payload are then jointly protected by the inner code, which constrains local GC content to 33.3\%--66.7\% and limits the maximum homopolymer length to 4~nt.

During readout, Beezy first recovers payloads and headers through inner decoding, aggregates reads by payload and validates headers using the checksum. It then combines payload sequence features with cyclic ranks and read frequencies to recover sorting positions, leaving gaps for missing strands (Fig.~\ref{fig:architecture}e). The retrieval key restores the original arrangement of data and parity payloads, allowing the outer code to correct residual errors and erasures, after which reversing the XOR operation recovers the file. This implementation uses a Reed--Solomon (RS) outer code~\cite{wicker1999} and a constrained convolutional inner code, as described in Methods.

In the tree representation used here, each payload is represented by its initial base and four ordered successor lists for A, T, G and C (Fig.~\ref{fig:architecture}c). Because this mapping is a bijection between nucleotide sequences and valid feature representations (Supplementary Sections~1.1 and~1.2), distinct payloads always differ in at least one feature and therefore receive a unique position when sorted by all five features (Methods). Consequently, when all payloads are correctly recovered and no strands are missing, the decoder reproduces the exact same tree order and uses the retrieval key to restore the original strand positions.

\newcommand{\strandOrderFigure}[1][!htbp]{%
\begin{figure}[#1]
\centering
\includegraphics[width=\linewidth]{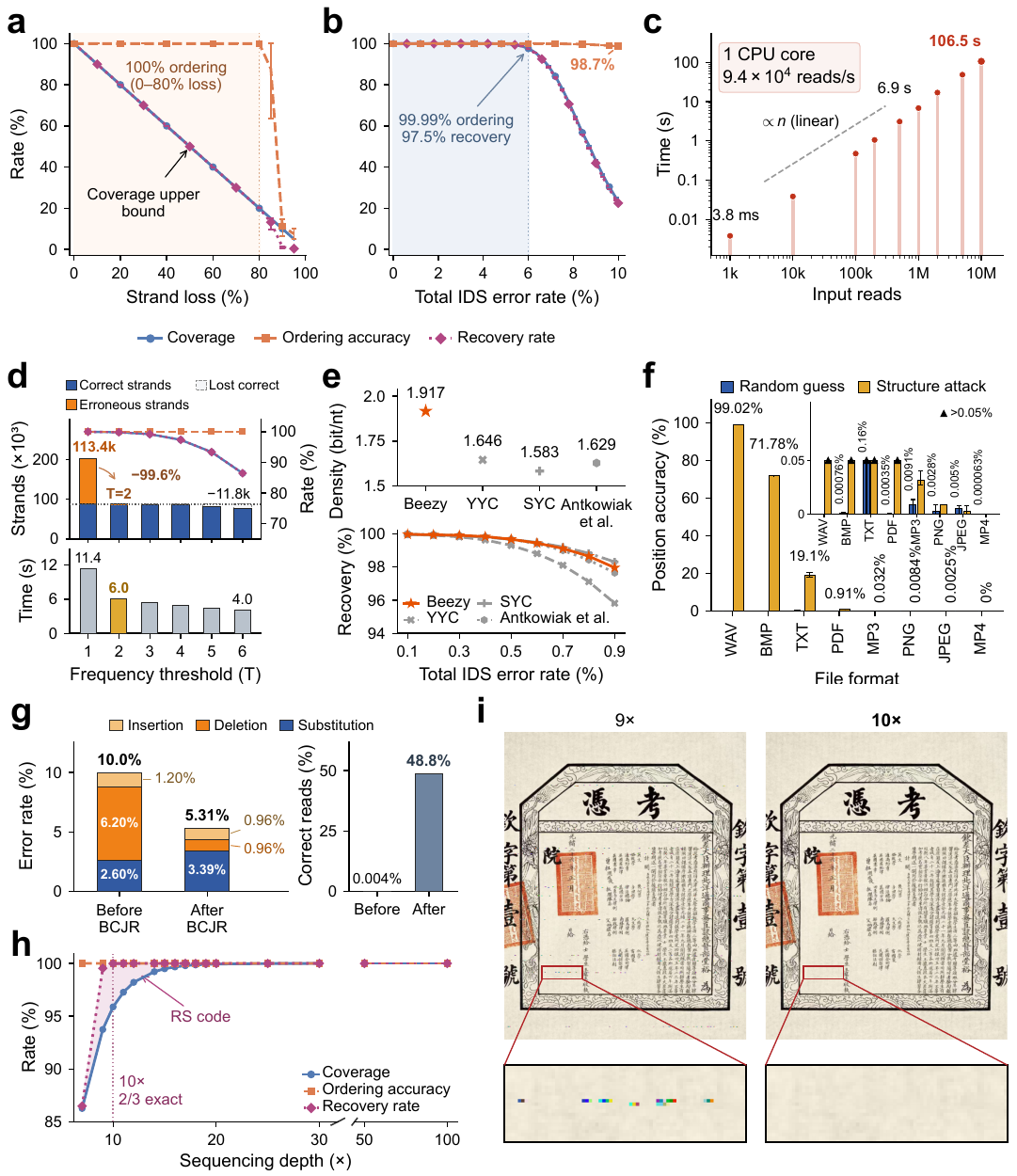}
\caption{\textbf{Strand order recovery and file recovery with error correction.} \textbf{a}, Strand dropout without sequence errors at a frequency threshold of $T=1$. \textbf{b}, Recovery under mixed IDS errors at $100\times$ depth. \textbf{c}, Order recovery time versus input read count on one CPU core. The dashed line indicates linear scaling. \textbf{d}, Effects of the frequency threshold at $10\times$ depth and 0.3\% total IDS error. Top, strand counts (bars, left axis) and coverage, ordering accuracy and data recovery rate (curves, right axis). Bottom, order recovery time. \textbf{e}, DNA net information density (top) and data recovery rate (bottom) for four schemes using 96~nt strands. Panels \textbf{a--e} used no inner or outer error correction. \textbf{f}, Position accuracy for random guessing and keyless reconstruction with basic format information and a 30~min search limit. The inset enlarges 0--0.05\%. Triangles mark values above this range. \textbf{g}, Insertion, deletion and substitution rates (left) and fraction of correct reads (right) before and after BCJR decoding. \textbf{h}, Coverage and ordering accuracy before RS decoding and data recovery rate after RS decoding at 10\% total IDS error. \textbf{i}, Images recovered at $9\times$ and $10\times$ in one sampling series. Insets show the same region. For measurements repeated three times, values are means and error bars indicate the range.}
\label{fig:strand-order}
\end{figure}%
}

\subsection*{Strand order recovery}

We first tested whether Beezy could recover strand positions without inner or outer error correction. The simulations used strands encoded from a BMP image with 44~nt payloads and 4~nt headers (Supplementary Section~2), while the scaling benchmark varied strand count separately; each parameter sweep used three randomized trials.

To assess the effect of strand dropout in the absence of IDS errors, we varied strand loss from 0 to 80\%. Across all tested levels, every retained strand was correctly positioned, giving 100\% ordering accuracy and coverage equal to the retained fraction, including 20\% coverage at 80\% dropout across all three trials (Fig.~\ref{fig:strand-order}a). These results show that combining tree order with cyclic ranks repeating every 64 positions resolves original positions even after substantial strand loss, whereas longer gaps at higher dropout levels introduce ambiguity across rank cycles and reduce ordering accuracy (Supplementary Section~2.3).

We next introduced IDS errors with equal probabilities across the three error types at $100\times$ sequencing depth~\cite{heckel2019channel}. At a total error rate of 6\%, mean coverage and data recovery rate were 97.65\% and 97.47\%, respectively, and ordering accuracy was 99.99\%. At 10\% total error, ordering accuracy remained at 98.69\%, with coverage of 23.41\% and data recovery rate of 22.49\% (Fig.~\ref{fig:strand-order}b). Because error proportions vary across synthesis and sequencing technologies~\cite{yan2025stairloop,antkowiak2020,zhao2024chn}, we also tested substitution, insertion and deletion separately; at a 9\% error rate, mean ordering accuracy exceeded 96\% for each type (Supplementary Fig.~2a--c). These results show that increasing error rates primarily reduced coverage and data recovery rate, while assigned strands retained high ordering accuracy despite uncorrected nucleotide errors.

\strandOrderFigure[p]

In a comparison of ordering rules, tree feature ordering and lexicographic ordering yielded similar recovery performance under most tested conditions on the image dataset, whereas tree feature ordering achieved higher ordering accuracy under certain insertion and deletion error conditions on text with a shared prefix. These results show that Beezy's order recovery pipeline can use different ordering rules, with the choice affecting the robustness of position recovery from erroneous strands with particular payload structures (Supplementary Section~3.1 and Supplementary Figs.~3--5).

At large input sizes, Beezy's measured order recovery time increased approximately linearly with the number of input reads, and a single CPU core achieved a throughput of approximately $9.4\times10^4$ reads per second at ten million reads (Fig.~\ref{fig:strand-order}c). In addition, applying a frequency threshold of $T=2$ during decoding removed 99.6\% of erroneous strands while maintaining a data recovery rate of approximately 99.83\%, reducing mean order recovery time from 11.36~s to 6.02~s ($10\times$ sequencing depth, 0.3\% total IDS error; Fig.~\ref{fig:strand-order}d). Timing by processing stage, the effect of tree feature length and comparisons across frequency thresholds are provided in Supplementary Section~2.5 and Supplementary Figs.~6--7.

We next encoded the same file with Beezy, the yin--yang codec (YYC), Siyuan Code (SYC) and the scheme of Antkowiak et al., all using 96~nt strands without inner or outer error correction. Each Beezy strand comprised a 4~nt header and a 92~nt payload, which was mapped directly to nucleotides after reversible pseudorandomization. Net information density in DNA was 1.917~bit/nt for Beezy and 1.583--1.646~bit/nt for the other three schemes (Fig.~\ref{fig:strand-order}e, top). Beezy's mean data recovery rate was 97.96\%, within the 95.82--98.31\% range of the other schemes at $10\times$ sequencing depth and a total IDS error rate of 0.9\% (Fig.~\ref{fig:strand-order}e, bottom). The encoding parameters and metric definitions are given in Supplementary Section~2.7.

Overall, keeping the global order map digitally allows each strand to use only a 4~nt header while maintaining high ordering accuracy under strand loss and read errors and approximately linear recovery time at scale. In addition, to evaluate the data protection provided by separating payloads from ordering information, we conducted position inference experiments on files in eight formats with public pseudorandomization masks and no retrieval key (Fig.~\ref{fig:strand-order}f; Supplementary Section~2.8). For files whose payloads offer few clues to block order, separating the payload from its order information provides some protection against reconstruction without the retrieval key.

\subsection*{Strand positioning with error correction}

In a coded system, Beezy positions the payloads recovered by the inner decoder and marks missing positions as erasures for the outer decoder. We tested this arrangement with a convolutional inner code and an RS outer code at a 10\% total simulated IDS error rate with asymmetric error proportions (Supplementary Section~4). BCJR inner decoding consistently produced 48~nt outputs with a total residual error rate of 5.315\%, reducing insertion and deletion errors and leaving substitutions as the predominant residual error type (Fig.~\ref{fig:strand-order}g, left). Fully correct reads increased from 0.004\% to 48.79\% after decoding (Fig.~\ref{fig:strand-order}g, right), supplying a large population of correct sequences of equal length for order recovery.

To test whether these reads could be assembled into a file, we recovered strand positions for the 96,055 coded strands with Beezy before RS decoding and varied sequencing depth at the same 10\% total IDS error rate. At low depths, data recovery rate after RS decoding exceeded coverage before RS decoding, reflecting the outer code's correction of residual errors within strands and recovery of unassigned positions as erasures (Fig.~\ref{fig:strand-order}h). The mean data recovery rate reached 99.53\% at $9\times$ depth. Two of three trials recovered the file exactly at $10\times$ depth despite mean coverage of 95.88\% before RS decoding, and all three trials recovered the file exactly at $11\times$ depth. Figure~\ref{fig:strand-order}i shows one sampling series from $9\times$ to $10\times$. Combined with error correction, Beezy therefore enabled complete file recovery at low sequencing depth even when some strands could not be placed.

\FloatBarrier

\begin{figure}[!htb]
\centering
\includegraphics[width=\linewidth]{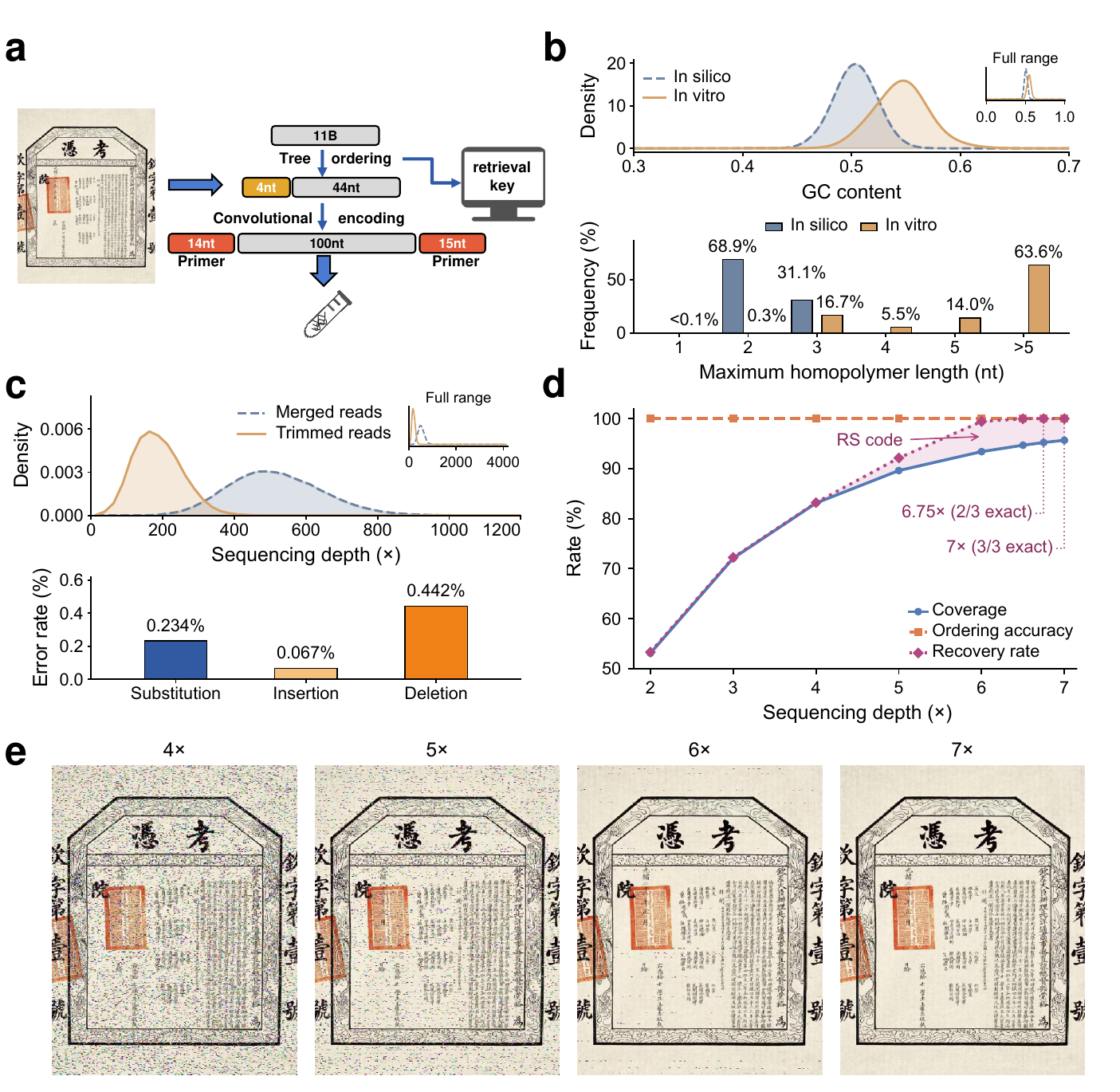}
\caption{\textbf{In vitro validation.} \textbf{a}, Encoding of the image into 100~nt inserts and synthesis of 129~nt strands including primers. \textbf{b}, GC content and maximum homopolymer length of designed inserts and merged reads. \textbf{c}, Sequencing depth distributions before and after trimming (top; inset, full range) and error rates after trimming (bottom). \textbf{d}, Coverage, ordering accuracy and data recovery rate across sequencing depths. Labels give the number of exact file recoveries among three subsamples. Points show means across three random subsamples; error bars indicate the min--max range. \textbf{e}, Reconstructed images at $4\times$, $5\times$, $6\times$ and $7\times$.}
\label{fig:experimental}
\end{figure}

\subsection*{In vitro experiment}

To test whether Beezy could reconstruct the complete file from experimental reads, we encoded the same BMP image with the coded system described in Methods into a pool of 96,055 synthesized oligonucleotides and read it by paired-end sequencing. Each molecule contained a 100~nt encoded insert and flanking primers, giving a total length of 129~nt (Fig.~\ref{fig:experimental}a); the net information density for this configuration is reported in Supplementary Section~5.

The designed inserts had a mean GC content of 50.25\%, and their longest homopolymers contained either two or three nucleotides, accounting for 68.9\% and 31.1\% of the designs, respectively (Fig.~\ref{fig:experimental}b). The merged sequencing reads showed a higher mean GC content of 54.54\% and a broader distribution of maximum homopolymer lengths. The statistics for the merged reads included the encoded inserts, flanking sequences, and the UMI, fixed sequence and poly(C) tail introduced during library preparation.

We used the primer binding sequences flanking the encoded region and the upstream fixed library sequence to locate and extract the encoded regions from the merged reads, yielding approximately 18.19 million reads. Reference alignment detected all 96,055 designs in this pool, with read depths ranging from $4\times$ to $568\times$ and a mean of $186.3\times$ (Fig.~\ref{fig:experimental}c). Deletions were the predominant error type in the trimmed reads, with a rate of 0.442\% per base, compared with 0.234\% for substitutions and 0.067\% for insertions. Additional read quality and error profiles are shown in Supplementary Figs.~9--13.

We randomly subsampled the trimmed reads and performed data recovery at sequencing depths from $2\times$ to $7\times$, with three subsamples at each depth. Mean coverage increased from 53.09\% at $2\times$ to 95.67\% at $7\times$ (Fig.~\ref{fig:experimental}d), and ordering accuracy was 100\% at every tested depth. Here, accuracy was calculated using strand origins inferred from reference alignment; the alignments were used only to check recovered positions and did not guide decoding. Mean data recovery rate reached 92.12\% at $5\times$ and 99.43\% at $6\times$. We recovered the file exactly in two of the three subsamples at $6.75\times$ sequencing depth and in all three at $7\times$, with visible corruption declining correspondingly (Fig.~\ref{fig:experimental}e). These experiments demonstrate complete in vitro file recovery at $7\times$ sequencing depth.

\begin{figure}[!htbp]
\centering
\includegraphics[width=\linewidth]{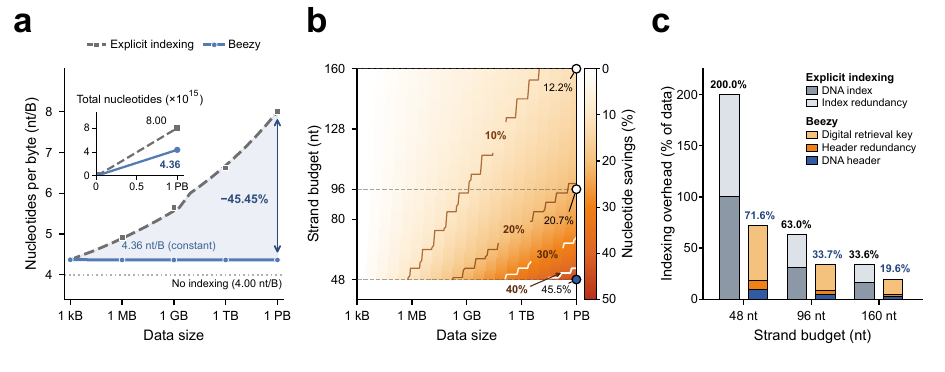}
\caption{\textbf{Nucleotide requirements, savings and indexing overhead.} \textbf{a}, Calculated nucleotides per source byte for explicit indexing and Beezy at a strand budget of 48~nt for data sizes from 1~kB to 1~PB. The dotted line marks the baseline without indexing (4.00~nt/B), and the inset shows total nucleotide requirements. \textbf{b}, Nucleotide savings relative to explicit indexing across data sizes and strand budgets from 48 to 160~nt. Panels a and b exclude error correction redundancy. \textbf{c}, Indexing overhead for 1~PB of data at an inner code rate of 0.5, separated into positioning fields within strands, their error correction redundancy and the digital retrieval key, expressed relative to the source data size. DNA overhead is converted to equivalent bytes at 4~nt/B. Strand budgets refer to sequence lengths before inner coding. All calculations exclude primers.}
\label{fig:nucleotide-requirements}
\end{figure}

\subsection*{Nucleotide requirements and storage capacity}

To compare the nucleotide requirements of Beezy and explicit indexing for storing the same amount of data, we calculated the nucleotides required per source byte (nt/B) for data sizes from 1~kB to 1~PB and strand budgets before coding from 48 to 160~nt, excluding primers and error correction redundancy. The 48~nt budget corresponds to the combined 44~nt payload and 4~nt header in the laboratory configuration. For 1~PB of data at a 48~nt strand budget, the requirement decreased from 8.00~nt/B with explicit indexing to 4.36~nt/B with Beezy, achieving nucleotide savings of 45.45\% (Fig.~\ref{fig:nucleotide-requirements}a). As data size increased, more strands were required, so explicit indices had to grow longer to distinguish them, whereas the Beezy header remained at 4~nt, widening the difference between the two schemes (Fig.~\ref{fig:nucleotide-requirements}b). For the same 1~PB of data, nucleotide savings at strand budgets of 96 and 160~nt were 20.65\% and 12.18\%, respectively. These results show that storing the global position mapping digitally reduces positioning overhead within strands as storage scale increases, with the greatest benefits for short strands and large datasets.

To further compare positioning information overhead between the two schemes, we converted the positioning fields within DNA strands and their error correction redundancy to equivalent bytes, added the digital retrieval key and expressed the combined indexing overhead relative to the source data size. When storing 1~PB of data at an inner code rate of 0.5, Beezy had lower combined indexing overhead than explicit indexing at strand budgets before coding of 48, 96 and 160~nt (Fig.~\ref{fig:nucleotide-requirements}c). At a strand budget of 96~nt, the retrieval key accounted for 25.00\% of the source data size. Including the header and its error correction redundancy brought Beezy's combined indexing overhead to 33.70\%, compared with 63.01\% for explicit indexing and its error correction redundancy (Supplementary Section~6.2, Supplementary Figs.~14 and 15b, and Supplementary Table~3). Inner coding increases the number of nucleotides required for positioning fields within strands, whereas the digital retrieval key size remains unchanged. Thus, storing the global position mapping digitally can reduce both the positioning fields within DNA strands and the redundancy required to protect them, yielding lower combined indexing overhead across the two media under these configurations.

\begin{table}[!htbp]
\caption{\textbf{Positioning information and capacity bounds of DNA storage schemes.}}
\label{tab:index-configurations}
\centering
\begingroup
\fontsize{9bp}{11}\selectfont
\setlength{\tabcolsep}{2.2pt}
\renewcommand{\arraystretch}{1.0}
\renewcommand{\tabularxcolumn}[1]{m{#1}}
\newcommand{\schemeheader}[2]{\shortstack[c]{\strut\textbf{#1}\\[-1pt]\strut#2}}
\begin{tabularx}{\textwidth}{@{}
  >{\raggedright\arraybackslash}m{0.21\textwidth}
  >{\hsize=0.87\hsize\linewidth=\hsize\centering\arraybackslash}X
  >{\hsize=1.15\hsize\linewidth=\hsize\centering\arraybackslash}X
  >{\hsize=1.25\hsize\linewidth=\hsize\centering\arraybackslash}X
  >{\hsize=0.85\hsize\linewidth=\hsize\centering\arraybackslash}X
  >{\hsize=0.88\hsize\linewidth=\hsize\centering\arraybackslash}X
  >{\centering\arraybackslash\bfseries\boldmath}m{0.18\textwidth}@{\rule[-8.5pt]{0pt}{22pt}}}
\toprule
\textbf{Metric} & \schemeheader{Song}{\textbf{et al.}~\cite{song2022}} & \schemeheader{Antkowiak}{\textbf{et al.}~\cite{antkowiak2020}} & \schemeheader{DNA}{\textbf{Fountain}~\cite{erlich2017}} & \textbf{YYC}~\cite{ping2022} & \textbf{SYC}~\cite{li2026siyuan} & Beezy\\
\midrule
Region length (nt) & 164 & 60 & 152 & 160 & 134 & $\ell$\\
Positioning information & 16~nt & 12~nt & 16~nt & 16~nt & 16~bit & \textbf{4~nt}\\
Information length & 140~nt & 42~nt & 128~nt & 128~nt & 216~bit & $p$~nt\\
Strand count bound & $4^{16}$ & $4^{12}$ & $4^{16}$ & $4^8$ & $2^{16}$ & $4^p$\\
Capacity bound & 140~GiB & 168~MiB & 128~GiB & 1~MiB & $\sim 1.7$~MiB & $p\,4^{p-1}$~B\\
Synthesized sequences & 210,000 & 16,383 & 72,000 & 10,103 & 1,253 & 96,055\\
Order recovery & Index & Index & PRNG seed & Index & Index & Features and key\\
\bottomrule
\end{tabularx}
\par\vspace{4pt}
\begin{minipage}{\textwidth}
\footnotesize
\raggedright
Reported configurations exclude primers and adapters. Capacity bounds omit outer code redundancy. For Beezy, $p=\ell-4-r$, where $r$ is the redundancy length in nt; the laboratory experiment uses $\ell=100$~nt and $p=44$~nt. Configuration and calculation details are given in Supplementary Section~6.1.3.
\end{minipage}
\endgroup
\end{table}
\FloatBarrier

To compare positioning overhead and theoretical storage scale across existing DNA storage schemes, we summarized reported coding configurations in Table~\ref{tab:index-configurations}. Existing schemes rely on explicit indices or pseudorandom seeds within strands~\cite{antkowiak2020,song2022,ping2022,erlich2017,li2026siyuan}, so the number of possible index or seed values determines their theoretical limits on strand count and storage capacity. In contrast, because Beezy restores strand order using payload sequence features and an external retrieval key, its theoretical limits are not constrained by the length of the positioning field within each strand. Its strand count bound is $4^p$, the number of distinct possible payloads, with a corresponding storage capacity bound of $p\,4^{p-1}$~B, where $p=\ell-4-r$.

\FloatBarrier

\pdfbookmark[1]{Discussion}{main-Discussion}
\section*{Discussion}
Beezy reduces the sequence space devoted to positioning within DNA strands by storing the complete position map digitally and recovering strand order from payload sequence features and short headers of fixed length. Under the conditions analysed here for large datasets, this architecture allows more nucleotides within a given strand length to carry data, reducing both strand count and total nucleotides required. The benefit is particularly relevant to short strands, in which positioning fields occupy a larger fraction of available sequence space. Because oligonucleotide pool synthesis platforms have length limits and the yield of complete target sequences decreases as strand length increases~\cite{yu2024synthesis,jo2024synthesis}, shortening positioning fields provides more room for data encoding under synthesis length constraints (Fig.~\ref{fig:nucleotide-requirements}b).

In experiments with synthesized DNA, Beezy combined with inner and outer error correction codes achieved complete file recovery at a sequencing depth of $7\times$. When positioning fields and data payloads are jointly protected by an inner code, shortening the positioning fields at the same code rate can also reduce the corresponding coding redundancy, leaving more space for payloads and their protection. The architecture can be configured with inner and outer error correction codes according to channel error characteristics and recovery requirements, and with ordering rules suited to payload characteristics, allowing it to accommodate different synthesis and sequencing conditions.

As strand count grows, the order information required to reconstruct an unordered pool must still be preserved through either sequence encoding or external mapping; Beezy shifts this growing global map from DNA to a digital retrieval key while keeping a fixed 4~nt strand header. Under the fixed width packing model used here, excluding primers and error correction redundancy, storing 1~PB requires retrieval keys of approximately 534~TB and 250~TB for strand lengths before coding of 48~nt and 96~nt, respectively, corresponding to 53.41\% and 25.00\% of the source data size (Supplementary Fig.~14). However, both writing and readout costs for DNA storage remain substantially higher than those for disk or magnetic tape storage~\cite{lauhoff2026storage}. Beezy therefore reduces synthesized nucleotides and DNA writing costs at the expense of additional digital storage, and its practical benefit depends on synthesis cost savings, key maintenance overhead and readout conditions.

For large datasets, further work could organize data into independently accessible pools or blocks with their own error correction and retrieval keys. Physical partitioning or selective amplification could enable partial readout~\cite{organick2018random}, restricting each order recovery task to the selected unit. The cyclic rank used here repeats every 64 sorting positions, so access unit size needs to be selected according to strand loss and sequence errors, with ambiguity between rank cycles evaluated (Supplementary Section~2.3). For long term archiving, further work is needed on retrieval key storage and access methods to ensure that the corresponding key is available when a DNA pool is read.

\section*{Methods}
\pdfbookmark[1]{Methods}{main-Methods}

\subsection*{Data preparation and encoding}
The source file is divided into blocks of 11 bytes, with zero padding in the final block where necessary. Before error correction coding, each block is XORed with a mask of the same length determined by its original position. This reversible pseudorandomization reduces repeated payloads while allowing each block to be restored from its original position. The mask definition is given in Supplementary Section~1.3.

Outer Reed--Solomon (RS) coding~\cite{wicker1999} is applied independently to each byte column across groups of consecutive data blocks over $\mathrm{GF}(256)$. For $D$ data blocks, $R=\lceil0.10D\rceil$ parity blocks are distributed as evenly as possible among groups of at most 200 data blocks, with no more than 255 symbols per codeword. Data blocks followed by parity blocks define the original order. The binary sequences are converted to nucleotide payloads by mapping every two bits from left to right using $00\mapsto A$, $01\mapsto C$, $10\mapsto G$ and $11\mapsto T$. Each 11 byte block yields a payload of 44 nt.

\subsection*{Tree ordering and retrieval key construction}
Tree ordering uses the sequence features extracted from each payload. For a payload $\boldsymbol{s}=s_1\cdots s_P$ of length $P=44$, the successor list $Q_{\alpha}=(s_{i+1}:1\leq i<P,\ s_i=\alpha)$ collects the bases following $\alpha$ in their original order. The four lists $Q_A$, $Q_T$, $Q_G$ and $Q_C$, together with the initial base $s_1$, form the sequence features. The formal definition and proof of invertibility are given in Supplementary Section~1.1.

Tree order is the lexicographic order of the complete feature tuple $(Q_A,Q_T,Q_G,Q_C,s_1)$, using $A<T<G<C$ within each list. If one list is a prefix of another, the shorter list comes first. The retrieval key records the resulting permutation $\pi$, where $\pi(r)$ is the original position of the strand at position $r\in\{0,\ldots,N-1\}$ in tree order. During recovery, a recovered position $r$ in tree order is mapped through $\pi$ to its original data or parity position.

\subsection*{Header design and inner coding}
A fixed 4 nt header precedes each payload and contains two fields:

\begin{itemize}
\Bodyfont
\item
\textbf{Checksum (1 nt).} The cyclic rank and complete payload features determine a checksum of two bits, represented by one nucleotide. After decoding, the checksum is recalculated; agreement with the stored value validates the header. The function is specified in Supplementary Section~1.3.

\item
\textbf{Cyclic rank (3 nt).} The value $r\bmod64$ is represented by three digits in base four with $0,1,2,3$ mapped to $A,T,G,C$, respectively.

\end{itemize}

The header and payload are jointly protected by a constrained convolutional inner code with rate 1/2, following the constrained coding approach of StairLoop~\cite{yan2025stairloop} with a redesigned codebook. The encoder has 16 states, each representing the previous input nucleotide pair. This state and the current input pair determine four output nucleotides, after which the current pair becomes the next state. The codebook constrains every 12 nt sliding window to contain 4--8 G or C nucleotides and limits homopolymers to 4 nt. Encoding starts in state $AA$ and terminates with an additional $AA$ input pair. The 4 nt header and 44 nt payload produce a 100 nt encoded strand, including the termination segment. The complete codebook construction and constraint verification are given in Supplementary Section~4.1.

\subsection*{Inner decoding and read aggregation}
\textbf{Inner decoding.} Decoding combines the convolutional code's trellis with an IDS channel model. The BCJR forward--backward algorithm evaluates the likelihood of each output of four nucleotides against the observed read and sums over compatible state and alignment paths. Marginal posterior probabilities for each input nucleotide determine the decoded header and payload. The channel likelihoods, joint state definition and recursions are given in Supplementary Section~4.2.

\textbf{Read aggregation.} Reads with the same decoded payload $x$ are pooled, with support $f(x)=\sum_h n_x(h)$, where $n_x(h)$ counts original reads carrying header $h$ and payload $x$, including their multiplicity. Let $m_x=\max_h n_x(h)$ and let $\mathcal{V}_x$ contain the observed headers that pass the checksum for $x$. For a frequency threshold $T$, the header decision set is

\begin{equation}
\mathcal{D}_x=\begin{cases}
\operatorname*{arg\,max}_h n_x(h),&m_x\geq T,\\
\mathcal{V}_x,&m_x<T.
\end{cases}
\end{equation}
We use $T=2$. Acceptance requires $f(x)\geq T$, $|\mathcal{D}_x|=1$ and $\mathcal{D}_x\subseteq\mathcal{V}_x$. Each payload that passes these criteria is paired with its uniquely selected header and support $f(x)$. The resulting $M$ distinct sequences are sorted by their complete sequence feature tuples for position recovery.

\subsection*{Order recovery}
Position recovery assigns the $M$ filtered sequences to the $N$ positions of the original tree order, leaving gaps for missing strands. Sequences are indexed by $i\in\{1,\ldots,M\}$ in their relative tree order, and $c_i$ denotes the cyclic rank in the selected header of sequence $i$. For a selected subset $\mathcal{I}$, admissible assigned positions $r_i$ satisfy $0\leq r_i<N$ and $r_i\bmod64=c_i$ for $i\in\mathcal{I}$, with $r_i<r_j$ whenever $i<j$ in $\mathcal{I}$ to preserve sequence order. Support frequency determines the order in which sequences are processed for positioning.

Recovery proceeds through initialization, completion in descending frequency and path selection. The configuration thresholds and detailed matching rules are given in Supplementary Section~2.3.

\begin{enumerate}
\Bodyfont
\item
\textbf{Initial positioning.} Complete frequency layers are selected from highest to lowest support until at least $\lceil N/4\rceil$ sequences are included. Under the tree order, cyclic rank and position boundary constraints, forward and reverse passes determine each sequence's earliest and latest admissible positions, respectively. Agreement between the two passes determines the positions of the selected sequences. If positioning fails, the lowest frequency group is set aside and positioning is retried with the remaining sequences. A successful position assignment is accepted; unsuccessful retries stop when fewer than $\lceil N/5\rceil$ sequences remain or only the highest frequency group remains. Sequences set aside remain available for subsequent completion. The rationale for these settings is described in Supplementary Section~2.3.

\item
\textbf{Progressive completion.} Remaining sequences are introduced in descending frequency. Assigned neighbours, or the ends of the original tree order, bound each sequence's allowed interval. Admissible positions are unoccupied positions within this interval that match its cyclic rank. Within each frequency layer, a sequence is assigned when it has only one admissible position and no other sequence in that layer can occupy it; positions reserved by unresolved sequences with higher frequencies are excluded. Each assignment narrows the remaining intervals, and the rule is repeated until no further assignments can be made before introducing the next layer.

\item
\textbf{Alternative initialization and path selection.} If the strict path places fewer than $\lceil\min(N,M)/2\rceil$ sequences after completion, an alternative path starts from the original initial set. When fewer than $\lceil N/4\rceil$ sequences survive filtering, there are too few to form the required initial set. Strict initialization is then skipped, and all sequences that pass filtering enter the alternative path. It first attempts bidirectional positioning; if the two directions disagree and $N\rho(1-\rho)^{64}\leq1$, it selects a subset that preserves tree order and maximizes the number of assignments, where $\rho=\min(M_0/N,1)$ and $M_0$ is the number of sequences used for initialization. Both paths are expanded using the interval and cyclic rank rules above. The path assigning more positions is selected, with ties favouring the strict path. Completion is repeated from the initial assignments of the selected path with an additional check for inversions between new assignments and existing or other proposed assignments. Assignments involved in an inversion are deferred and reconsidered as further sequences are introduced. When $T=1$, remaining unassigned sequences with frequency 1 are assigned to unoccupied positions by one-to-one minimum-cost matching, using cyclic rank constraints and estimates of relative rank within intervals bounded by existing assignments or the ends of the original tree order.

\end{enumerate}

Finally, assigned positions in tree order are mapped through the retrieval key $\pi$ to the original data and parity positions. Positions that remain unresolved are left empty for outer decoding.

\subsection*{Outer decoding and file reconstruction}
Recovered byte blocks are arranged in their original RS groups, with missing blocks treated as erasures in every byte column. Each column is decoded independently. Corrected data blocks are XORed with their original masks, concatenated in order and stripped of trailing padding.

\subsection*{Simulation experiments}
Simulated reads are generated by uniformly sampling strands with replacement at the specified depth and introducing IDS errors. Read loss is applied where specified. For the BCJR and file recovery experiments, the relative proportions of IDS error types follow DNA StairLoop~\cite{yan2025stairloop}. Read generation, experimental conditions and the stages included in each evaluation are detailed in Supplementary Sections~2 and~4.

\subsection*{DNA synthesis, library preparation and sequencing}
A pool of 96,055 distinct oligonucleotides was synthesized by Dynegene Technologies using the DYHOW-3B platform and phosphoramidite solid-phase chemistry. Each oligonucleotide was 129 nt long, comprising a 100 nt insert encoded with Beezy and flanked by the primer binding sequences \texttt{TCGCACCAGCGTGT} (14 nt) at the 5$^{\prime}$ end and \texttt{CACTGCGGCTCCTCA} (15 nt) at the 3$^{\prime}$ end. Following synthesis, the oligonucleotides were cleaved from the solid support and eluted with ammonium hydroxide.

Single-stranded libraries were prepared from 100 ng DNA. Following denaturation at 95~$^{\circ}$C for 2 min and cooling on ice, tailing and ligation were performed using Adapter T7 and T7 Enzyme Mix at 37~$^{\circ}$C for 15 min, followed by incubation at 95~$^{\circ}$C for 2 min. Extension with Exp-7 and PCR Mix was performed at 98~$^{\circ}$C for 2 min, 63~$^{\circ}$C for 2 min and 72~$^{\circ}$C for 5 min. The products were purified using QuarAcces Hyper Pure Beads, followed by Adaptor I5 ligation with T4 DNA Ligase at 25~$^{\circ}$C for 15 min and a second bead purification. Libraries were amplified using Pre-Primer and PCR Mix with an initial denaturation at 98~$^{\circ}$C for 45 s; 10 cycles of 98~$^{\circ}$C for 15 s, 60~$^{\circ}$C for 30 s and 72~$^{\circ}$C for 30 s; and a final extension at 72~$^{\circ}$C for 5 min. Amplified libraries were purified using QuarAcces Hyper Pure Beads.

The library structure included a 12 nt unique molecular identifier (UMI) followed by the 20 nt fixed sequence \texttt{TTCTGAGCGAATAGGAGTCC} upstream of the synthesized oligonucleotide, and a poly(C) tail downstream. Distributions of library fragment lengths were assessed using an Agilent 2100 Bioanalyzer with the High Sensitivity DNA Kit, and concentrations were measured using a Qubit 3.0 Fluorometer with the Qubit dsDNA HS Assay Kit. Libraries were sequenced on an Illumina NovaSeq 6000 using $2\times150$ bp paired-end reads.

\subsection*{Sequencing data processing and recovery analysis}
Raw paired reads were filtered, merged and trimmed to remove flanking sequences before decoding. Subsets at different sequencing depths underwent inner decoding, read aggregation, order recovery and outer decoding. Data recovery rate was calculated by comparing the reconstructed bytes with the original file. Ordering accuracy in the sequencing experiment was calculated using strand origins identified by Bowtie~2 reference alignments~\cite{langmead2012bowtie2}. Read processing and sampling procedures are described in Supplementary Section~5; metric definitions are provided in Supplementary Sections~2.1, 2.8.3 and~6.1.

\section*{Data availability}
Raw paired-end sequencing data are available on figshare (\url{https://doi.org/10.6084/m9.figshare.34700607.v1})~\cite{han2026beezysequencing}.

\section*{Code availability}
The Beezy code repository is \url{https://github.com/TaoHanJasmine/Beezy}.

\pdfbookmark[1]{References}{main-References}
\renewcommand{\refname}{References}

\pdfbookmark[1]{Acknowledgements}{main-Acknowledgements}
\section*{Acknowledgements}
This work is supported by the National Key Research and Development Program of China (2025YFC3409900), the Tianjin Municipal Science and Technology Major Program (25ZXZSSS00390), the Tianjin Future Industry Science and Technology Major Project (25ZXWCSY00290), the Emerging Frontiers Cultivation Program of Tianjin University Interdisciplinary Center, and the Independent Research Project of State Key Laboratory of Synthetic Biology (HCZC-202605A).

\section*{Author contributions}
G.Q. and T.H. conceived the study, developed the methodology, implemented the software and performed the simulations. T.H. analysed the data, designed the laboratory experiments and wrote the original draft. The laboratory experiments were performed by a commercial service provider. H.W. supervised the study and acquired funding.

\section*{Competing interests}
The authors declare no competing interests.

\clearpage
\endgroup

\pagenumbering{arabic}
\setcounter{section}{0}
\setcounter{figure}{0}
\setcounter{table}{0}
\setcounter{equation}{0}
\setcitestyle{numbers,open={(},close={)}}
\captionsetup[figure]{labelfont={bf},name={Supplementary Figure},labelsep=period,justification=raggedright,singlelinecheck=false}
\captionsetup[table]{labelfont={bf},name={Supplementary Table},labelsep=period,justification=raggedright,singlelinecheck=false}
\setstretch{1.41}
\raggedbottom
\makeatletter
\setlength{\@fptop}{0pt}
\setlength{\@fpsep}{14pt}
\setlength{\@fpbot}{0pt plus 1fil}
\makeatother
\renewcommand{\thesection}{\arabic{section}}
\renewcommand{\thesubsection}{\thesection.\arabic{subsection}}
\renewcommand{\thesubsubsection}{\thesubsection.\arabic{subsubsection}}
\setcounter{tocdepth}{2}
\renewcommand{\theequation}{\arabic{equation}}
\renewcommand{\thepage}{\arabic{page}}
\normalsize
\thispagestyle{titlepage}
\pdfbookmark[0]{Supplementary Information}{supplement}
{\parindent=0pt
\null\vskip21pt
\hbox to \textwidth{\hfill}
\vskip20pt\nointerlineskip
{\Titlefont\textbf{Supplementary Information}\par}
\vskip36pt}
\tableofcontents
\clearpage

\section{Sequence features, tree ordering and strand headers}\label{sec:codec-definition}

\subsection{Sequence feature extraction and invertibility}\label{note:definitions}
\subsubsection{Definition of the sequence features}
Beezy extracts each payload's initial base and four ordered successor lists for tree construction. Let $\boldsymbol{\Sigma}=\{A,T,G,C\}$ and $\boldsymbol{s}=s_1\cdots s_n\in\boldsymbol{\Sigma}^n$, with $n\geq1$. As an auxiliary representation, reverse $\boldsymbol{s}$ and form its cyclic rotations. The row $\boldsymbol{R}_i$ starts with the character at original position $i$ and reads backwards cyclically through the sequence:

\begin{equation}\label{eq:rotation-rows}
\boldsymbol{R}_i[j]=s_{\,1+((i-j)\bmod n)},\qquad 1\leq i,j\leq n.
\end{equation}
Thus $\boldsymbol{R}_i[1]=s_i$, whereas $\boldsymbol{R}_i[n]=s_{i+1}$ for $i<n$ and $\boldsymbol{R}_n[n]=s_1$. Enumerate the rows as $\boldsymbol{R}_1,\ldots,\boldsymbol{R}_n$. Read the character in the last column of $\boldsymbol{R}_n$ as the initial base $s_1$. For each remaining row, use its first character to select the A, T, G or C group and append its last character to that group. Process rows $\boldsymbol{R}_1,\ldots,\boldsymbol{R}_{n-1}$ in increasing $i$. For each base $\alpha\in\boldsymbol{\Sigma}$, denote the resulting string by $\boldsymbol{Q}_{\alpha}(\boldsymbol{s})$:

\begin{equation}\label{eq:tree-definition}
\boldsymbol{Q}_{\alpha}(\boldsymbol{s})=(\boldsymbol{R}_i[n]:1\leq i<n,\ \boldsymbol{R}_i[1]=\alpha),\qquad
\mathcal{T}(\boldsymbol{s})=(s_1,\boldsymbol{Q}_A,\boldsymbol{Q}_T,\boldsymbol{Q}_G,\boldsymbol{Q}_C).
\end{equation}
All $n$ characters in the last column are retained: one as the initial base and $n-1$ in the four ordered strings. Their total length is $n-1$, giving $n=1+\sum_{\alpha\in\boldsymbol{\Sigma}}|\boldsymbol{Q}_{\alpha}|$. For $\boldsymbol{s}=\mathtt{ATGATCC}$, the four strings are $\mathtt{TT}$, $\mathtt{GC}$, $\mathtt{A}$ and $\mathtt{C}$, with initial base A. When $n=1$, the four strings are empty and the initial base gives the entire sequence.

\subsubsection{Inverse mapping and proof of bijectivity}
Fix $n\geq1$. Let $\boldsymbol{\Sigma}^n$ be the set of length-$n$ nucleotide sequences and let $\boldsymbol{\mathcal{V}}_n=\mathcal{T}(\boldsymbol{\Sigma}^n)$. The transformation defined in Eq.~\ref{eq:tree-definition} is the mapping

\begin{equation}\label{eq:forward-map}
\mathcal{T}:\boldsymbol{\Sigma}^n\longrightarrow\boldsymbol{\mathcal{V}}_n,\qquad
\boldsymbol{s}\longmapsto(s_1,\boldsymbol{Q}_A(\boldsymbol{s}),\boldsymbol{Q}_T(\boldsymbol{s}),\boldsymbol{Q}_G(\boldsymbol{s}),\boldsymbol{Q}_C(\boldsymbol{s})).
\end{equation}
For $\boldsymbol{v}=(\alpha,\boldsymbol{Q}_A,\boldsymbol{Q}_T,\boldsymbol{Q}_G,\boldsymbol{Q}_C)\in\boldsymbol{\mathcal{V}}_n$, where $\alpha\in\boldsymbol{\Sigma}$ is the initial base component of the input, construct a sequence recursively by

\begin{equation}\label{eq:inverse-recursion}
y_1=\alpha,\qquad
r_j=\left|\{i:1\leq i\leq j,\ y_i=y_j\}\right|,\qquad
y_{j+1}=\boldsymbol{Q}_{y_j}[r_j],\quad 1\leq j<n.
\end{equation}
Here $r_j$ counts occurrences of the current base $y_j$ in the reconstructed prefix, and $[r_j]$ selects that group's $r_j$th character. Define $\mathcal{D}(\boldsymbol{v})=y_1\cdots y_n$. For $n=1$, the recursion consists only of $y_1=\alpha$.

\begin{proposition}\label{prop:tree-bijection}
The recursion defines a mapping $\mathcal{D}:\boldsymbol{\mathcal{V}}_n\to\boldsymbol{\Sigma}^n$ that is well defined and satisfies

\begin{equation}\label{eq:inverse-identities}
\mathcal{D}\circ\mathcal{T}=\operatorname{id}_{\boldsymbol{\Sigma}^n},
\qquad
\mathcal{T}\circ\mathcal{D}=\operatorname{id}_{\boldsymbol{\mathcal{V}}_n}.
\end{equation}
Therefore $\mathcal{T}$ is a bijection and $\mathcal{D}=\mathcal{T}^{-1}$.

\end{proposition}
\begin{proof}
\textbf{(i) Establish $\mathcal{D}\circ\mathcal{T}=\operatorname{id}_{\boldsymbol{\Sigma}^n}$.} Take any $\boldsymbol{s}=s_1\cdots s_n\in\boldsymbol{\Sigma}^n$ and apply Eq.~\ref{eq:inverse-recursion} to $\mathcal{T}(\boldsymbol{s})$. Since the first component of $\mathcal{T}(\boldsymbol{s})$ is $s_1$, the definition of $\mathcal{D}$ gives $y_1=s_1$. Suppose $y_i=s_i$ for all $1\leq i\leq j$, where $j<n$. Then $r_j$ counts occurrences of $s_j$ in $s_1\cdots s_j$. Since the rows forming $\boldsymbol{Q}_{s_j}(\boldsymbol{s})$ are arranged by increasing original position, its $r_j$th entry is the last character of row $\boldsymbol{R}_j$. Hence

\begin{equation}\label{eq:inverse-induction}
y_{j+1}=\boldsymbol{Q}_{s_j}(\boldsymbol{s})[r_j]
=\boldsymbol{R}_j[n]=s_{j+1}.
\end{equation}
This also shows that every requested group entry exists. Induction yields $y_i=s_i$ for all $1\leq i\leq n$, so $\mathcal{D}(\mathcal{T}(\boldsymbol{s}))=\boldsymbol{s}$. For $n=1$, the same identity follows from $y_1=s_1$. Every $\boldsymbol{v}\in\boldsymbol{\mathcal{V}}_n$ equals $\mathcal{T}(\boldsymbol{s})$ for some $\boldsymbol{s}$, so the recursion is defined throughout $\boldsymbol{\mathcal{V}}_n$. Its output is determined solely by $\boldsymbol{v}$, establishing that $\mathcal{D}$ is a mapping with a unique output.

\textbf{(ii) Establish $\mathcal{T}\circ\mathcal{D}=\operatorname{id}_{\boldsymbol{\mathcal{V}}_n}$.} Take any $\boldsymbol{v}\in\boldsymbol{\mathcal{V}}_n$. By the definition of $\boldsymbol{\mathcal{V}}_n$, there exists $\boldsymbol{s}\in\boldsymbol{\Sigma}^n$ such that $\boldsymbol{v}=\mathcal{T}(\boldsymbol{s})$. Applying (i) gives

\begin{equation}\label{eq:right-inverse}
\mathcal{T}(\mathcal{D}(\boldsymbol{v}))
=\mathcal{T}\bigl(\mathcal{D}(\mathcal{T}(\boldsymbol{s}))\bigr)
=\mathcal{T}(\boldsymbol{s})
=\boldsymbol{v}.
\end{equation}
Both composition identities hold. Thus $\mathcal{T}$ and $\mathcal{D}$ are mutually inverse mappings, and $\mathcal{T}$ is a bijection.

\end{proof}
In particular, $\mathcal{T}(\boldsymbol{s})=\mathcal{T}(\boldsymbol{t})$ if and only if $\boldsymbol{s}=\boldsymbol{t}$. Thus distinct payload sequences have distinct sequence features, comprising the initial base and four ordered successor lists. For illustration, applying $\mathcal{D}$ to $(\mathtt{A},\mathtt{TT},\mathtt{GC},\mathtt{A},\mathtt{C})$ reconstructs

\begin{equation*}
\mathtt{A}\ \to\ \mathtt{AT}\ \to\ \mathtt{ATG}\ \to\ \mathtt{ATGA}\ \to\ \mathtt{ATGAT}\ \to\ \mathtt{ATGATC}\ \to\ \mathtt{ATGATCC}.
\end{equation*}

\subsubsection{Equivalent successor representation and feature extraction}
The identities $\boldsymbol{R}_i[1]=s_i$ and $\boldsymbol{R}_i[n]=s_{i+1}$ for $i<n$ give

\nopagebreak[4]
\begin{equation}\label{eq:successor-equivalence}
\boldsymbol{Q}_{\alpha}(\boldsymbol{s})=(s_{i+1}:1\leq i<n,\ s_i=\alpha).
\end{equation}
Each group is therefore the ordered successors of one base in the original sequence. The implementation obtains these four strings by scanning adjacent pairs $(s_i,s_{i+1})$ and appending $s_{i+1}$ to the group selected by $s_i$. Together with the initial base $s_1$, these strings provide the features used to construct the trees.

The initial base identifies the starting point of reconstruction. For example, $\mathtt{ATA}$ and $\mathtt{TAT}$ both give $\boldsymbol{Q}_A=\mathtt{T}$ and $\boldsymbol{Q}_T=\mathtt{A}$, with empty G and C groups. Starting from A reconstructs $\mathtt{ATA}$, whereas starting from T reconstructs $\mathtt{TAT}$.

\subsection{Tree construction, ordering and repeated payloads}\label{note:ordering}
\subsubsection{Building trees from the extracted features}
Sequence features are extracted separately from each strand. The corresponding components from multiple strands are then inserted into prefix trees to construct the tree representations. Each successor list is one component of the sequence features; the initial base is also included in the ordering.

Each input strand is identified by its original position. To insert a feature string into a prefix tree, start at the root and follow one branch per character. For example, $\mathtt{TG}$ follows the T branch and then the G branch. Create a branch when it does not yet exist, and store the strand's original position at the node reached after the final character. Strings with a common beginning use the same initial branches. An empty string stores its strand position at the root.

To obtain the strand order, start at the root and read any strand numbers stored at the current node. Then follow its A branch and apply the same rule until that branch is fully processed, before proceeding to T, G and C. A shorter feature is therefore read before a longer feature that extends it: $\mathtt{T}$ precedes $\mathtt{TT}$. This traversal gives lexicographic order under $A<T<G<C$.

The implementation repeats tree insertion and traversal for the initial base, then $\boldsymbol{Q}_C$, $\boldsymbol{Q}_G$, $\boldsymbol{Q}_T$ and $\boldsymbol{Q}_A$. Within each pass, strands with equal values of the component being compared retain their preceding order. The final order thus compares $\boldsymbol{Q}_A$ first; ties are resolved using $\boldsymbol{Q}_T$, $\boldsymbol{Q}_G$, $\boldsymbol{Q}_C$ and finally the initial base. This is equivalent to sorting by

\begin{equation}\label{eq:complete-tree-key}
K(\boldsymbol{s})=(\boldsymbol{Q}_A(\boldsymbol{s}),\boldsymbol{Q}_T(\boldsymbol{s}),\boldsymbol{Q}_G(\boldsymbol{s}),\boldsymbol{Q}_C(\boldsymbol{s}),s_1).
\end{equation}

\subsubsection{Sequence features, tree representations and ordering}
The sorting key contains all components of the sequence features, so distinct payloads have distinct sorting keys. Specifically, Proposition~\ref{prop:tree-bijection} gives

\begin{equation}\label{eq:complete-key-injective}
K(\boldsymbol{s})=K(\boldsymbol{t})\quad\Longleftrightarrow\quad
\mathcal{T}(\boldsymbol{s})=\mathcal{T}(\boldsymbol{t})\quad\Longleftrightarrow\quad \boldsymbol{s}=\boldsymbol{t}.
\end{equation}
Each component string determines where the strand's original position is stored in its corresponding tree. Reading the path from the root to that node recovers the string. The four successor lists and the initial base can therefore be recovered from their corresponding tree paths, showing that tree construction preserves sequence feature information without loss.

For example, $\mathtt{ATG}$ and $\mathtt{ATC}$ both have $\boldsymbol{Q}_A=\mathtt{T}$, so their strand numbers occupy the same node in the tree for the A group. Their strings for the T group are $\mathtt{G}$ and $\mathtt{C}$, respectively, and separate them in the tree for the T group.

For a collection of distinct payloads, fixed tree construction and traversal rules determine the strand order independently of the input order. When the same collection is recovered completely and correctly, applying the same rules reproduces the encoder's tree ordering. Each original position appears exactly once in the sorted list. The retrieval key records the resulting one-to-one correspondence between positions in tree order and original positions, allowing the original strand order to be restored.

\subsubsection{Shared partial features and duplicate payloads}
Strands with different payloads can share individual successor lists, while their complete sorting keys remain distinct by Eq.~\ref{eq:complete-key-injective}. Such shared partial features are resolved by comparing the remaining components of the sorting key. Directly encoding identical source blocks under the same nucleotide mapping produces identical complete payloads and hence identical sorting keys. Reducing this repetition requires a transformation of the source blocks before nucleotide mapping.

Repetition is quantified below by grouping source blocks or strands according to the value being compared: block contents, complete payloads or successor lists for A. Every member of a group containing at least two elements contributes to the repeated count. Dividing this count by the total number of source blocks or strands gives the corresponding repeated fraction.

\subsubsection{Role of reversible pseudorandomization}
Beezy reduces repeated payloads through reversible pseudorandomization determined by position using XOR before nucleotide mapping. For source block $d_j$ at original position $j$, the transformation is $\widetilde d_j=d_j\oplus w_j$, where $\oplus$ denotes XOR. The mask $w_j$ has the same length as the block and is reproducibly generated using SHAKE-256 from its original position. The transformed input thus depends on both the source content and its position. Once the original order is restored, the same masks recover the source blocks through $d_j=\widetilde d_j\oplus w_j$.

For the reversible pseudorandomization experiments below, the file was sequentially partitioned into data blocks of 11~B, with zero padding added to the final partial block. The data blocks were arranged in groups of fixed capacity, and Reed--Solomon encoding was performed vertically across corresponding byte positions within each group to produce parity blocks of 11~B. Both data and parity blocks were then mapped to DNA payloads of 44 nt using the mapping from bits to bases $00\to\mathrm{A}$, $01\to\mathrm{C}$, $10\to\mathrm{G}$ and $11\to\mathrm{T}$.

The image used in the laboratory experiment contained 87,322 source blocks, of which 30,830 belonged to repeated groups before pseudorandomization (35.31\%). Adding 8,733 RS parity strands increased the pool to 96,055 strands while leaving the repeated count at 30,830, giving a fraction of repeated complete payloads of 32.1\%. With pseudorandomization enabled, all 96,055 payloads in the resulting pool were distinct.

In this processed pool, 9,506 strands still shared a successor list for A with another strand (9.9\%). These lists averaged 10.76~nt across all 96,055 strands in the pool. Comparing the complete sorting keys distinguished every strand, including those sharing a successor list for A.

\begin{figure}[!htbp]
\centering
\includegraphics[width=0.9\textwidth]{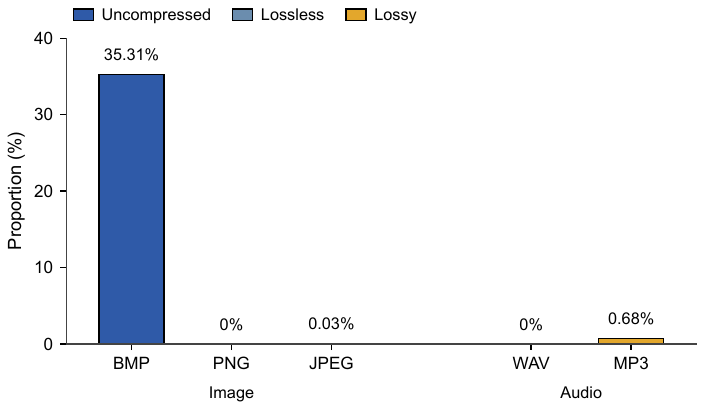}
\caption{Source block repetition across file formats representing the same content. The same image was saved as uncompressed BMP, losslessly compressed PNG and lossily compressed JPEG, and the same audio recording as uncompressed WAV and lossily compressed MP3. Bars show the fraction of repeated source blocks in each file before reversible pseudorandomization, counting all occurrences of blocks with identical contents.}
\label{fig:repeated-blocks}
\addcontentsline{toc}{subsection}{\protect\numberline{\thefigure}Source block repetition across file formats}
\end{figure}

To examine how file representation affects source block repetition, we compared BMP, PNG and JPEG versions of the same image and WAV and MP3 versions of one recording. Compression reduced the tested image's fraction of repeated blocks from 35.31\% in BMP to 0\% in PNG and 0.03\% in JPEG (Fig.~\ref{fig:repeated-blocks}). Both audio representations had fractions of repeated blocks below 1\%, although MP3 had more repetition than WAV. After reversible pseudorandomization, data block payloads were distinct within each of the five files; inverse transformation recovered each file exactly.

\subsubsection{Repetition of complete payloads under uniform sampling}\label{note:prefix-probability}
To quantify chance repetition of complete payloads, consider $m$ independently sampled sequences, each uniform over the $M=4^x$ nucleotide strings of length $x$. This is the classical birthday problem: determining the probability that at least two samples take the same value. Denote this probability by $p_{\mathrm{repeat}}$.

For $m\leq M$, conditional on the first $k$ sequences being distinct, the next sequence differs from all of them with probability $1-k/M$. Multiplying these conditional probabilities gives the probability that all sequences are distinct; taking the complement gives $p_{\mathrm{repeat}}$. For $m>M$, repetition is certain by the pigeonhole principle. Thus

\begin{equation}\label{eq:prefix-repeat}
p_{\mathrm{repeat}}=
\begin{cases}
1-\displaystyle\prod_{k=0}^{m-1}\left(1-\frac{k}{4^x}\right),&m\leq4^x,\\
1,&m>4^x.
\end{cases}
\end{equation}
Under this model, any given pair of sequences is identical with probability $4^{-x}$. The event of at least one repetition is the union of the pairwise equality events over all $\binom{m}{2}$ sequence pairs. Applying the union bound gives

\begin{equation}\label{eq:prefix-bound}
p_{\mathrm{repeat}}\leq\min\left(1,\binom{m}{2}4^{-x}\right)
=\min\left(1,\frac{m(m-1)}{2\,4^x}\right).
\end{equation}
For $m=10^5$ and a complete payload length of $x=44$~nt, this bound is approximately $1.62\times10^{-17}$.

\subsection{Reversible pseudorandomization and header parameters}
\label{sec:codec-parameters}
\textbf{Reversible pseudorandomization.} A mask determined by block position allows identical source blocks at different positions to acquire different order representations. SHAKE-256 generates an 11~B mask for each block from a fixed seed and the block's original position. After zero padding, the block is XORed with this mask before RS encoding. Following error correction, the decoder regenerates the mask from the original position and applies XOR again to restore the source block.

\textbf{Header checksum.} The header contains a cyclic rank of three nucleotides and a checksum of one nucleotide. The cyclic rank is written as three digits in base four with weights 16, 4 and 1 from left to right. Mapping $0,1,2,3$ to $A,T,G,C$ gives the sequence $z$. The checksum combines $z$ with the payload features $(s_1,Q_A,Q_T,Q_G,Q_C)$ to check their consistency after decoding. BLAKE2s produces a digest of 1~B from these inputs; its value modulo four is mapped to the checksum nucleotide using the same rule. During decoding, the checksum is recomputed from the cyclic rank and payload and compared with the character in the header. Agreement indicates that the header passes the check.

\section{Strand order recovery: methods and additional results}\label{note:simulation}

Simulations of file storage use the dataset and encoding configuration described in the main text. Experiments varying input size or feature length use separately generated sequences. Core order recovery is evaluated without error correction codes; complete file reconstruction combines BCJR inner decoding with RS outer decoding.

\textbf{Read generation.} For a pool of $N$ strands, uniform sampling with replacement produces $Nd$ sampling attempts at depth $d$, allowing individual strands to be sampled different numbers of times. An erasure probability for whole reads determines whether an entire sampled read is lost. Sequence errors are introduced through insertion, deletion and substitution (IDS): before each source nucleotide, an inserted base is drawn uniformly from the four nucleotides with the specified insertion probability; the source nucleotide is independently deleted with the deletion probability. A source nucleotide that is not deleted is replaced by one of the other three bases, chosen uniformly, with the substitution probability.

\subsection{Metric definitions and statistical summaries}\label{sec:simulation-metrics}
Let $N$ denote the number of reference positions and $\mathcal{A}$ the set of $K$ assigned candidates. For candidate $c$, let $\widehat{i}_c$ be its assigned position and $n_{ci}$ the number of supporting reads originating from reference position $i$. Ordering accuracy is the fraction of supporting reads in assigned candidates whose source positions match the assigned positions. Source identities are used only for evaluation after recovery. Coverage and ordering accuracy are defined as

\begin{equation}\label{eq:simulation-accuracy}
C=\frac{K}{N},\qquad A_{\mathrm{order}}=\frac{\sum_{c\in\mathcal{A}}n_{c\widehat{i}_c}}{\sum_{c\in\mathcal{A}}\sum_{i=1}^{N}n_{ci}}.
\end{equation}
Ordering accuracy is undefined when $K=0$. A correctly positioned strand can still contain nucleotide errors. Strand accuracy measures the fraction of filtered strands whose payloads exactly match a reference payload, with each distinct strand sequence counted once.

Data recovery rate is the fraction of source bytes correctly recovered at their original positions. Let $B$ be the number of source bytes, and let $b_j$ and $\widehat b_j$ denote the reference and recovered byte at position $j$. Then

\begin{equation}\label{eq:simulation-recovery-post-rs}
R_{\mathrm{byte}}=\frac{1}{B}\sum_{j=1}^{B}\mathbf{1}\{\widehat b_j\text{ is valid and }\widehat b_j=b_j\}.
\end{equation}
Each consecutive group of four payload nucleotides encodes one byte. Missing or invalid groups count as mismatches, and byte positions remain fixed. Parity and padding are excluded from the denominator counting bytes in the original file. Data recovery rate is evaluated before RS decoding in order recovery experiments and after RS decoding in file reconstruction experiments. Exact file recovery requires identity with every byte of the original file.

Each sweep uses three randomized trials, with rates calculated separately for each trial. Plotted points show their arithmetic mean; where shown, error bars indicate the min--max range. Order recovery time measures elapsed time on one Intel Xeon Gold 6348 CPU core at 2.60~GHz.

\subsection{Strand dropout and order recovery}
To isolate the effect of strand dropout (Fig.~2a), we randomly removed strands from the reference sequences without errors. Each remaining strand had a frequency of 1, with the frequency threshold set to 1. Three independent randomized trials evaluated dropout levels from 0 to 95\%. The decoder received the original sequence count and retrieval key. At 85\% dropout, all 13,099 remaining strands received position assignments in each trial. One trial misassigned 4,794 strands, giving 63.4\% ordering accuracy, whereas the other two achieved 100\%. At 90\% and 95\% dropout, mean ordering accuracy decreased to 11.18\% and 7.56\%, respectively. The ambiguity in the cyclic rank and recovery rules underlying this transition are described in Section~\ref{sec:recovery-configuration}.

\subsection{Recovery configuration and behaviour under strand loss}
\label{sec:recovery-configuration}
\begingroup\setstretch{1.20}
\textbf{Initial positioning.} Let $N$ be the number of original tree positions and $M$ the number of sequences that pass filtering. Initialization starts with sequences of high support frequency to establish positions for subsequent completion. A small set provides less ordering information, whereas a larger set includes sequences with lower support and increases the positioning workload. The target size is therefore set empirically to $\lceil N/4\rceil$. When $M\geq\lceil N/4\rceil$, sequences are selected in descending frequency until this size is reached, with all sequences at the same frequency included together. The resulting set may exceed the target size and undergoes positioning in both directions.

\textbf{Positioning retries.} When bidirectional positioning fails, the lowest frequency group is set aside and positioning is retried with the remaining sequences. This reduces the influence of sequences with weaker support, but also leaves fewer sequences to constrain positioning. To limit further reduction, $\lceil N/5\rceil$ is used as an empirical stopping threshold, below the initial selection target. A successful position assignment is accepted at any attempted set size. If positioning still fails when fewer than $\lceil N/5\rceil$ sequences remain, or only the highest frequency group remains, retries stop. Sequences set aside remain available for subsequent completion.

\textbf{Alternative initialization.} An alternative starting set is considered when the strict path assigns relatively few positions after completion. The number of possible assignments is bounded by both the $N$ positions and the $M$ sequences that pass filtering. We use half of $\min(N,M)$ as an empirical threshold for attempting the alternative path. If fewer than $\lceil\min(N,M)/2\rceil$ sequences are assigned, this path starts from the original initial set, before any frequency groups were removed. Restoring these sequences allows the alternative positioning to use the ordering information excluded during retries. The completed paths are then compared by their numbers of assigned positions, as described below. When $M<\lceil N/4\rceil$, too few sequences remain to form the initial set, so all $M$ sequences enter alternative initialization directly.

The alternative initialization first attempts bidirectional positioning using the selected set of sequences. If the two directions disagree, a position assignment maximizing the number of assigned sequences is sought when $E_{\mathrm{gap}}=N\rho(1-\rho)^{64}\leq1$. Here, $\rho=\min(M_0/N,1)$ and $M_0$ is the number of sequences used for initialization. This heuristic criterion uses sequence density to screen for gaps spanning the cyclic rank period of 64 positions. Feasible position assignments satisfy the tree order, cyclic ranks and position boundaries. They are ranked first by the number of assigned sequences, then by total support frequency, and finally by proximity to evenly spaced positions within the interval.

\textbf{Progressive completion.} Unassigned sequences, including those from the initial set, are processed in descending frequency. When a frequency group is processed, positions that unresolved sequences at higher frequencies could occupy are excluded from assignment to that group. Within a group, a sequence is assigned when it has one available position and no other sequence in that group can occupy it. Each new assignment updates the position intervals, after which processing resumes from the highest frequency among the remaining sequences.

\textbf{Path selection.} Both paths first undergo completion using the interval and cyclic rank constraints. The path assigning more positions is selected, with ties favouring the strict path; if strict initialization was skipped, the alternative path is used. Completion is then repeated from the initial assignments of the selected path, with an additional order check. New assignments that create an inversion relative to existing or other proposed assignments are deferred. When $T=1$, remaining unassigned sequences with frequency 1 are matched to unoccupied positions within intervals bounded by existing assignments or the ends of the original tree order, with edges restricted to positions sharing the sequence's cyclic rank. For a sequence with one-based rank $j$ among the $L$ filtered sequences with valid headers in tree order, the estimated position is $\widehat r_j=\operatorname{round}(jN/(L+1))$; an admissible edge to position $r$ has cost $1+|r-\widehat r_j|+d_j$, where $d_j$ is the number of admissible positions for that sequence. One-to-one minimum-cost matching determines the position assignments, with unmatched positions left empty.

\textbf{Recovery under strand loss.} In Fig.~2a, two of the three trials at 85\% strand loss correctly recover positions by bidirectional positioning. The other uses sparse positioning that preserves tree order and misplaces 4,794 strands, each displaced by 64 positions. This sample contains a gap of 69 positions in tree order, illustrating the cycle ambiguity associated with long gaps.

At 90\% and 95\% strand loss, the preceding recovery steps assign no positions, and subsequent matching relies primarily on the relative ranks of the remaining strands to estimate their original positions. Rank deviations caused by random strand loss cannot be corrected using already positioned strands, while candidate positions separated by integer multiples of 64 share the same cyclic rank. Matching can therefore select positions in the wrong rank cycle, leading to a substantial decrease in ordering accuracy.

\par\endgroup

\subsection{Recovery under IDS and isolated nucleotide errors}
\label{sec:simulation-errors}
\begin{figure}[!htbp]
\centering
\includegraphics[width=\textwidth]{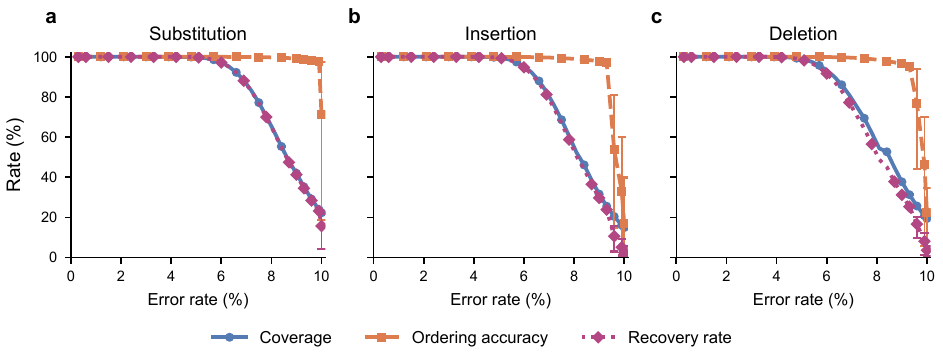}
\caption{\textbf{Order recovery under isolated errors.} \textbf{a--c}, Substitution, insertion and deletion errors, respectively. Coverage, ordering accuracy and data recovery rate across error rates. Points show means from three randomized trials. Error bars indicate the min--max range. Experimental settings are described in Section~\ref{sec:simulation-errors}.}
\label{fig:isolated-errors}
\addcontentsline{toc}{subsection}{\protect\numberline{\thefigure}Order recovery under isolated errors}
\end{figure}

The experiment with IDS errors (Fig.~2b) uses $100\times$ sequencing depth and a frequency threshold of 2. The total IDS error rate is divided equally among the three error types, ranging from 0 to 9.9\% in steps of 0.3 percentage points, with an additional 10\% endpoint. To compare individual error types, we vary one error rate from 0.3\% to 10\% on the same grid while setting the other two to zero (Supplementary Fig.~\ref{fig:isolated-errors}a--c). Each experiment is repeated three times independently, without inner or outer error correction.

At a 9\% error rate, mean ordering accuracy was 98.97\% for substitution, 97.75\% for insertion and 96.47\% for deletion. At 10\%, the corresponding values were 71.11\%, 16.78\% and 22.19\%. Thus, the decrease in ordering accuracy at the highest tested error rate was greater for insertion and deletion than for substitution.

\subsection{Order recovery speed and frequency filtering}
\label{sec:simulation-speed}
The scaling experiment (Fig.~2c) varies the reference sequence count from 100 to 1,000,000 across nine sizes, using payloads of 44 nt, headers of 4 nt and $10\times$ sequencing depth. The frequency threshold is 2, and the total IDS error rate is 0.3\%, divided equally among the three error types. Timing covers frequency counting, filtering of erroneous strands and position recovery. Supplementary Fig.~\ref{fig:stage-time} separates time spent counting frequencies from time spent recovering positions. Each randomized input is processed serially on one CPU core.

The filtering experiment (Fig.~2d) uses six frequency thresholds to evaluate the effects of frequency filtering on erroneous strand removal and data recovery. It uses the 87,322 data strands derived from the file at $10\times$ depth, with insertion, deletion and substitution rates each set to 0.1\%. Inner and outer error correction codes are not used. Strand accuracy, coverage, ordering accuracy and data recovery rate are evaluated together with order recovery time. For each randomized trial, order recovery time is the median of three repeated measurements.

Sequences corresponding to correct reads recur, whereas erroneous reads can produce different sequence variants. Frequency filtering exploits this difference, although increasing the threshold also removes correct sequences observed fewer times. To describe this effect, we approximate the occurrence counts of a particular correct sequence and a particular erroneous variant by $F_c\sim\operatorname{Poisson}(\lambda_c)$ and $F_e\sim\operatorname{Poisson}(\lambda_e)$, respectively. The means $\lambda_c$ and $\lambda_e$ are specific to the sequences considered. For an integer threshold $T\geq1$, a sequence is retained when its count is at least $T$, giving

\begin{align}\label{eq:frequency-retention}
R_c(T)&=\Pr(F_c\geq T)=1-e^{-\lambda_c}\sum_{f=0}^{T-1}\frac{\lambda_c^f}{f!},\\
R_e(T)&=\Pr(F_e\geq T)=1-e^{-\lambda_e}\sum_{f=0}^{T-1}\frac{\lambda_e^f}{f!}.
\end{align}
where $R_e(T)$ describes retention of a particular erroneous sequence; strand accuracy additionally depends on the abundances of correct and erroneous sequences. For an erroneous variant with low frequency, $\lambda_e\ll1$,

\begin{align}\label{eq:frequency-low-count}
R_e(1)&=1-e^{-\lambda_e}\approx\lambda_e,\\
R_e(2)&=1-e^{-\lambda_e}(1+\lambda_e)\approx\frac{\lambda_e^2}{2}.
\end{align}
Requiring a sequence to occur at least twice therefore reduces the retention probability for erroneous variants with low frequency from first to second order in $\lambda_e$. Further increases in $T$ reduce both $R_e(T)$ and $R_c(T)$, increasing the loss of correct sequences. In Fig.~2d, raising the threshold from 1 to 2 removed 99.6\% of erroneous strands while maintaining coverage and recovery near 99.83\%. Raising it to 3 filtered out approximately 548 additional correct strands on average, reducing both coverage and recovery to 99.20\%. The frequency model explains this tradeoff, and the measurements support $T=2$ under the tested conditions.

\subsection{Tree Feature Length}
\label{sec:simulation-feature}
To assess the effect of tree feature length, we use 100,000 simulated reference strands with payloads of 200 nt and headers of 4 nt. Payload length remains fixed while the extracted feature length takes values of 10, 20, 50, 100, 150 and 200 nt. Sequencing depth is $10\times$, the frequency threshold is 2, and insertion, deletion and substitution rates are each 0.1\%. No error correction codes are used. Supplementary Fig.~\ref{fig:tree-length}a,b shows runtime and recovery performance, respectively.

Shorter tree features are less discriminative and can increase feature collisions and the search burden. The high runtime at 10 nt is consistent with this mechanism. Increasing the feature length to 20 nt reduced mean order recovery time from 342.07 to 6.42~s and increased coverage from 94.79\% to 97.16\%. From 20 to 200 nt, coverage and data recovery rate remained close to 97.2\%, with ordering accuracy at 100\%, while mean runtime increased modestly from 6.42 to 9.10~s.

\subsection{Encoding parameters and recovery comparison}\label{note:codec-comparison}
Figure~2e compares Beezy with the yin--yang codec (YYC)~\cite{supp-ping2022}, Siyuan Code (SYC)~\cite{supp-li2026siyuan} and the scheme of Antkowiak et al.~\cite{supp-antkowiak2020}. All four methods encode the same BMP file of 960,534~B into strands of 96~nt, without primers or adapters. The encoding parameters used for this comparison are as follows.

\textbf{Beezy.} Each 96~nt strand comprises a 92~nt payload, corresponding to 23~B of source data, and a 4~nt header. The payload undergoes reversible pseudorandomization before nucleotide mapping. No additional constrained mapping or inner or outer error correction code is used. The minimum read frequency threshold is $T=1$.

\textbf{YYC.} Each binary segment contains 79 data bits and a 17-bit index. Two indexed segments are paired to generate one 96~nt DNA strand. The support base is A, \texttt{base\_reference} is \texttt{[0,1,0,1]}, and \texttt{current\_code\_matrix} is \texttt{[[1,1,0,0], [1,0,0,1], [1,1,0,0], [1,1,0,0]]}. The search count is 100, the maximum homopolymer length is 4, and the permitted GC content is 40--60\%. No RS error correction redundancy is added. The encoded pool contains 48,640 DNA strands and includes ten auxiliary binary segments.

\textbf{SYC.} Each 96~nt strand encodes 19~B of source data, a 2~B index and a 1~B hash checksum. The maximum homopolymer length is 2, and the GC content of each 5~nt sliding window is constrained to 20--80\%. Additional forbidden substrings are taken from the implementation's supplied motif list. No RS error correction redundancy is added. The encoded pool contains 50,555 strands.

\textbf{Antkowiak.} Each 96~nt strand contains a 12~nt index and an 84~nt payload region. No inner or outer error correction redundancy is added. The encoded pool contains 49,149 strands, including padding.

\textbf{Experimental conditions.} Sequencing depth is set to $10\times$, with reads sampled uniformly with replacement from the encoded pool. The total IDS error rate ranges from 0.1\% to 0.9\%, with equal probabilities for the three error types.

\textbf{Metrics.} Following the definition of net information density~\cite{supp-erlich2017}, let $d$ be the original file size in bits, $n$ the total number of encoded DNA strands and $\ell$ their common length in nucleotides. The net information density in DNA, in bit/nt, is

\begin{equation}\label{eq:comparison-density}
\rho = \frac{d}{n\ell}.
\end{equation}
The nucleotide count includes indices, checksums, auxiliary strands and padding in DNA. The four encoding pools contain 4,009,248~nt for Beezy, 4,669,440~nt for YYC, 4,853,280~nt for SYC and 4,718,304~nt for Antkowiak. Their net information densities are 1.917, 1.646, 1.583 and 1.629~bit/nt, respectively. Data recovery rate is defined in Section~\ref{sec:simulation-metrics}.

\subsection{Keyless ordering: methods and additional results}\label{note:security}

\subsubsection{Experimental setup}
To evaluate the protection provided by separating the retrieval key from DNA, we examined whether file structure could support recovery of strand order without the key. The experiment used one complete file from each of eight formats: BMP, JPEG, PNG, TXT, PDF, WAV, MP3 and MP4. BMP, JPEG and PNG represented the same image, and MP3 was derived from the WAV sample. These files therefore do not represent independent content samples across all formats.

Each strand carried a 44~nt payload corresponding to 11~B, with reversible pseudorandomization determined by position and 10\% Reed--Solomon redundancy. Unlike the calculations of storage overhead without error correction redundancy, these attacks used pools containing both data and parity strands. The experiment excluded DNA sequence errors and strand loss to isolate the task of inferring original strand positions.

The attacker received the unordered payloads, file format, source file size, data block count and payload length, but not the retrieval key, original file or true strand order. To assess how additional knowledge affected recovery, we compared two information conditions. Basic format information comprised fixed bytes specified by the format. Additional file information included file headers, prefixes or container metadata, as listed in Table~\ref{tab:extended-attacks}. For JPEG, the supplied prefix extended through the start-of-scan header; for MP4, all container metadata excluding media data were supplied. Both the values and positions of known bytes were provided. TXT has no fixed file header.

Each condition was repeated with three different random seeds, using independently permuted strand pools. Each repeat included a random guessing control based on one random permutation. Controls using the correct key recovered the original files byte for byte in all three repeats for all eight formats. The study comprised 45 attacks using file structure, 45 random guessing controls and three TXT attacks with an additional language prior.

Each attack used a single physical CPU core and had a search limit of 30~min. We compared recovery at 3, 10 and 30~min within the same search to assess whether longer searches improved recovery of strand order.

\subsubsection{Attack methods}
The attacks used local continuity and constraints imposed by the file format to judge whether a proposed strand order was plausible. Because the pseudorandomization masks were public, the attacker could restore the payload for a hypothesized strand position and assess whether the resulting content supported that placement.

Colours of neighbouring pixels in BMP images and adjacent sample values in WAV audio usually vary smoothly. Because different positions use different pseudorandomization masks, placing the same strand at different positions yields different decoded pixel or sample values. Differences between neighbouring pixels or samples tend to be smaller when the position is correct and larger when it is incorrect. The attacks used this difference to identify plausible positions and then refined the arrangement using continuity between neighbouring strands.

For the other formats, an incorrect order could violate encoding rules, fail checksums or prevent decoding. These constraints helped exclude implausible arrangements. Basic TXT attacks required valid UTF-8 and a complete final character, without statistics of character frequencies or language. JPEG and PNG orders were assessed by whether the reconstructed data supported decoding: JPEG used entropy decoding, whereas PNG additionally used chunk CRCs, DEFLATE decoding and scanline constraints. MP3 orders were assessed by frame synchronization, header consistency and whether the reconstructed audio stream could be decoded. Basic MP4 attacks checked container structure; additional container metadata enabled H.264/AAC decoding of the reconstructed media prefixes.

PDF offered complementary information at the beginning and end of the file. Objects and streams constrained the order from the beginning, whereas traditional cross-reference records and markers at the end of the file helped infer positions from the end. Positions inferred in this way were evaluated as recovery predictions.

Attacks constrained by file format used pruning and bounded backtracking to exclude candidate orders that violated requirements of the encoding or file structure while retaining alternatives for further search.

\subsubsection{Position accuracy and reconstruction results}\label{sec:attack-position-accuracy}
We measured recovery of strand order by position accuracy, the fraction of data strand positions requiring recovery that were assigned the correct strands. Positions containing known bytes and positions of parity strands were excluded from evaluation, although parity strands remained available as candidates. Let $U$ denote the set of evaluated positions. Position accuracy is defined as

\begin{equation}\label{eq:ordering-accuracy}
A_{\mathrm{pos}}=\frac{1}{|U|}\sum_{j\in U}\mathbf{1}\{\widehat{\pi}(j)=\pi_{\mathrm{true}}(j)\},
\end{equation}
where $\pi_{\mathrm{true}}(j)$ identifies the strand originally at position $j$, and $\widehat{\pi}(j)$ identifies the strand predicted for that position. Table~\ref{tab:basic-attacks} reports means and sample standard deviations across three repeats.

Figure~2f compares random guessing with position inference based on file structure when only basic format information was available. Under structure attacks, mean position accuracies were below 0.04\% for the JPEG, PNG, MP3 and MP4 samples, 0.91\% for PDF and 19.1\% for TXT, whereas attacks exploiting local smoothness achieved 71.78\% and 99.02\% for BMP and WAV, respectively. These results show that the effectiveness of keyless position inference varies with payload structure and that local continuity in the content can provide strong clues for recovering strand order.

The inferred partial order was completed by random assignment to produce files of the original length for decoding checks; positions filled in this way were not counted as successful inference. Across the 45 attacks under the two information conditions, no original file was recovered byte for byte, although the reconstructed BMP and WAV files passed format checks. Figure~\ref{fig:keyless-images} shows examples of BMP and JPEG reconstruction from the first repeat with basic format information alone and a 30~min search limit. Although many strand positions were recovered for BMP, the reconstructed image was visibly distorted. The reconstructed JPEG file could not be decoded as an image. These results show that high position accuracy or successful format checks do not necessarily imply clear and complete recovery of the original content. Under the attacks tested here, file structure helped recover part of the strand order but was insufficient for complete file recovery.

\subsubsection{Effects of additional information and search duration}
The protection provided by separating ordering information from DNA remained effective when additional file information was available. After file headers, prefixes, or container metadata were supplied, mean position accuracies remained below 0.05\% for JPEG, PNG, MP3 and MP4, and were 0.913\% for PDF (Table~\ref{tab:extended-attacks}). In particular, providing all 31,451~B of MP4 container metadata excluding media data yielded a mean position accuracy of only $6.29\times10^{-5}$\%. BMP and WAV retained position accuracies close to those obtained with basic format information alone, and none of the seven samples was recovered byte for byte. Compared with complete recovery using the correct key, these results show that keeping ordering information in a separate retrieval key can protect data even when additional file information is known.

The TXT sample exhibited a different recovery pattern when language information was supplied. The basic attack achieved a mean position accuracy of 19.1\%, whereas an additional generic language prior enabled exact recovery in all three repeats in approximately 3.25--3.30~s, within a search limit of 3~min. The prior described Chinese/Latin character ranges and the frequencies of individual characters and adjacent character pairs, estimated from 13,388 external transcript files containing 436,628 characters. Character combinations in text follow language patterns, which can support inference of strand order beyond encoding rules. This result illustrates the recovery behaviour of the text sample with additional language information.

Extending the search to 30~min did not fully recover the BMP, TXT or MP4 samples with basic format information alone. BMP mean position accuracy increased from $2.29\times10^{-3}$\% at 3~min to 71.78\% at 10~min and remained unchanged at 30~min. MP4 accuracy remained zero at all three time points, while TXT mean accuracy was 21.24\%, 19.76\% and 19.1\%, respectively. Within the 3--30~min observation window, longer searches improved ordering only for BMP among these three samples, without achieving complete recovery.

Together, these experiments show that Beezy supports complete recovery with the correct key while protecting several tested samples by storing ordering information separately from DNA. For these samples, neither disclosure of additional file information nor longer searches enabled complete recovery without the key.

\subsubsection{Order recovery without the retrieval key}\label{sec:keyless-theory}
Separating the retrieval key from DNA removes the direct map from tree order to original positions. We distinguish accidental ordering in a randomly sampled read stream from deliberate reconstruction using sequence content. The former admits an explicit probability bound; the latter depends on the information available to the attacker.

\paragraph*{Consecutive correct order among randomly sampled reads}
Assume $N\geq2$ reference strands and $M\geq1$ independent draws with replacement, with each strand equally likely. Let $X_t\in\{1,\ldots,N\}$ be the original position of read $t$. A length-$\ell$ window is correctly ordered when $X_{t+k}=X_t+k$ for $k=0,\ldots,\ell-1$, without wraparound. Let $Z_\ell$ count such windows and $L_{\max}$ be the longest one. For $1\leq\ell\leq\min(N,M)$, there are $N-\ell+1$ valid starting identities among $N^\ell$ possible windows, so

\begin{align}\label{eq:keyless-window}
\Pr(X_{t+k}&=X_t+k,\ 0\leq k<\ell)=\frac{N-\ell+1}{N^\ell},\\
\mathbb{E}[Z_\ell]&=(M-\ell+1)\frac{N-\ell+1}{N^\ell}.
\end{align}
Linearity of expectation gives this expression even though adjacent windows overlap. Since $L_{\max}\geq\ell$ implies $Z_\ell\geq1$, the union bound gives

\begin{align}\label{eq:keyless-run-bound}
\Pr(L_{\max}\geq\ell)
\leq\min\left\{1,(M-\ell+1)\frac{N-\ell+1}{N^\ell}\right\}
\leq\min\left\{1,\frac{M}{N^{\ell-1}}\right\}.
\end{align}
For any failure probability $0<\delta<1$, an integer $\ell\geq1+\log_N(M/\delta)$ therefore ensures $\Pr(L_{\max}\geq\ell)\leq\delta$. When $\ell>\min(N,M)$, the event is impossible. Summing the tail probabilities also bounds the expected longest window:

\begin{equation}\label{eq:keyless-expected-run}
\mathbb{E}[L_{\max}]
=\sum_{\ell=1}^{\min(N,M)}\Pr(L_{\max}\geq\ell)
\leq2+\sum_{\ell=3}^{\infty}\frac{M}{N^{\ell-1}}
=2+\frac{M}{N^2(1-1/N)}.
\end{equation}
For $N=10^5$ and $M=10^7$, the bounds give $\Pr(L_{\max}\geq3)<10^{-3}$, $\Pr(L_{\max}\geq4)<10^{-8}$. The upper bound on $\mathbb{E}[L_{\max}]$ is approximately 2. Thus, long correctly ordered segments are unlikely to arise directly in the random read stream even at $100\times$ sampling depth. The probability of at least one correctly ordered length-$\ell$ window is bounded by $C/N^{\ell-2}$ for a fixed depth $C=M/N$.

For independent but nonuniform sampling with strand probabilities $p_i$, the probability for a single window becomes $\sum_{i=1}^{N-\ell+1}\prod_{k=0}^{\ell-1}p_{i+k}$. The same union bound applies after replacing the window probability under uniform sampling by this expression.

\paragraph*{Order reconstruction using content}
An attacker can reorder reads rather than retain their acquisition order. For $n$ distinguishable strands assigned uniformly to $n$ unresolved positions, let $A$ be the fraction placed correctly. Each position is correct with probability $1/n$, whereas exactly one of the $n!$ permutations is fully correct. Hence

\begin{equation}\label{eq:keyless-permutation}
\mathbb{E}[A]=\frac{1}{n},\qquad
\Pr(\text{all positions correct})=\frac{1}{n!}.
\end{equation}
These results give the mean fraction of correctly assigned strands and the probability of a fully correct assignment under random permutation. Attacks using content require a conditional model. Let $Z=z$ denote all information available to the attacker, and let $\Theta$ be the target to recover. For order recovery, $\Theta$ is the unknown ordering map; for exact file recovery, it is the original file. A specified source distribution and encoding procedure induce the posterior $p(\theta\mid z)$. If $p_{(1)}(z)\geq p_{(2)}(z)\geq\cdots$ are its probabilities in decreasing order, the greatest probability that a list of at most $q$ guesses contains the target is

\begin{equation}\label{eq:keyless-guessing}
P_q^{\max}(z)=\sum_{i=1}^{\min(q,s_z)}p_{(i)}(z)
\leq\min\{1,q\,2^{-h(z)}\},
\qquad
h(z)=-\log_2\max_\theta p(\theta\mid z),
\end{equation}
Here $s_z$ is the number of possible targets given $z$. The equality follows by selecting the $q$ largest posterior probabilities; the bound follows because each is at most $2^{-h(z)}$. If all $s_z$ targets are equally likely, $P_q^{\max}(z)=\min(1,q/s_z)$ and $h(z)=\log_2s_z$. Defining $\Theta$ as the file also accounts for different strand assignments that reconstruct identical bytes.

For Beezy, $Z$ includes the observed sequences and any available headers, public rules for tree construction and coding, public pseudorandomization masks, file metadata and content priors. The cyclic rank specifies tree rank modulo 64 rather than original file position; the missing retrieval key maps these tree ranks to original positions. Known bytes, media continuity, language statistics and RS constraints can nevertheless favour particular mappings. The successful TXT reconstruction with a language prior illustrates the influence of such information. Together, the analysis and attack results show that keyless recovery depends on how strongly the available content information constrains the unknown ordering map.

\section{Ablation studies}\label{note:ablations}

\subsection{Effects of the ordering rule on order recovery}\label{sec:ordering-ablation}

Lexicographic ordering compares sequences from the beginning and determines their relative order at the first differing base. An error near the beginning can therefore move a strand away from others with similar remaining contents. Beezy orders strands by $K(s)=(Q_A(s),Q_T(s),Q_G(s),Q_C(s),s_1)$, first comparing the successor lists $Q_A$ for A and using the remaining components only when these lists are equal. The list $Q_A$ records the base immediately following each A in sequence order (Eq.~\ref{eq:successor-equivalence}). A change near the beginning need not alter this list, allowing unchanged successor relationships to continue distinguishing strands.

Consider $n$ distinct sequences sharing a prefix, whose lexicographic order is determined by the contents after that prefix. Select one sequence uniformly and replace the base at a specified prefix position with a specified alternative base, leaving all other sequences unchanged. The substituted base becomes the first difference from every other sequence, placing the altered sequence at the beginning or end of the group. For an original rank $r\in\{1,\ldots,n\}$ within the group, the expected absolute displacement is

\begin{equation}\label{eq:lex-prefix-displacement}
\mathbb{E}\!\left[|\Delta r_{\mathrm{Lex}}|\right]
=\frac{1}{n}\sum_{r=1}^{n}(r-1)=\frac{n-1}{2}.
\end{equation}
Moving to the end gives the same expectation. Under tree feature ordering, sequences with the same $Q_A$ occupy consecutive positions. If an error changes $s$ to $s'$ while preserving $Q_A(s')=Q_A(s)$, the strand remains in that group. For a group of $m$ sequences, with all other sequences unchanged,

\begin{equation}\label{eq:tree-feature-displacement}
|\Delta r_{\mathrm{Tree}}|\le m-1.
\end{equation}
If the strand's successor list for A differs from that of every other strand, $m=1$ and its ordering position is unchanged. This means that a strand can retain its position under tree feature ordering even when its full sequence is no longer correct. For example, substituting one of T, G or C for another in a shared prefix containing no A preserves every successor list for A. If these lists distinguish all strands, the substitution can change lexicographic order while leaving tree feature order unchanged.

To evaluate the contribution of tree feature ordering, we compared \texttt{Beezy\_Tree} with lexicographic ordering (\texttt{Beezy\_Lex}), retaining the same header format, frequency filtering, position recovery rules and metrics. The datasets were a BMP image and a synthetic label text file, encoding 87,322 and 10,240 payloads, respectively. The BMP payloads underwent position-dependent pseudorandomization. For the label text, we omitted pseudorandomization to preserve a shared prefix containing no A and examine how sequence errors affect the two ordering rules. The successor lists for A are distinct across all label text payloads. Both methods used a 44 nt ordering window, $100\times$ sequencing depth and a frequency threshold of $T=2$, without inner or outer error correction. Coverage, ordering accuracy and data recovery rate follow Section~\ref{sec:simulation-metrics}. Mixed IDS errors have equal probabilities for the three error types; conditions with only one error type vary only the specified error type.

Rates for mixed errors start at 0\% and rates for individual error types at 0.3\%; both increase in steps of 0.3 percentage points to 9.9\%, with an additional 10\% endpoint. In the uniform model, error probabilities are constant along the sequence. To concentrate errors towards the payload start, the error probability at each of the first 12 payload positions was set to three times that at each of the remaining 32 positions, while keeping the mean error probability across the payload unchanged. The header error probability was unchanged.

\begin{figure}[!htbp]
\centering
\includegraphics[width=\textwidth]{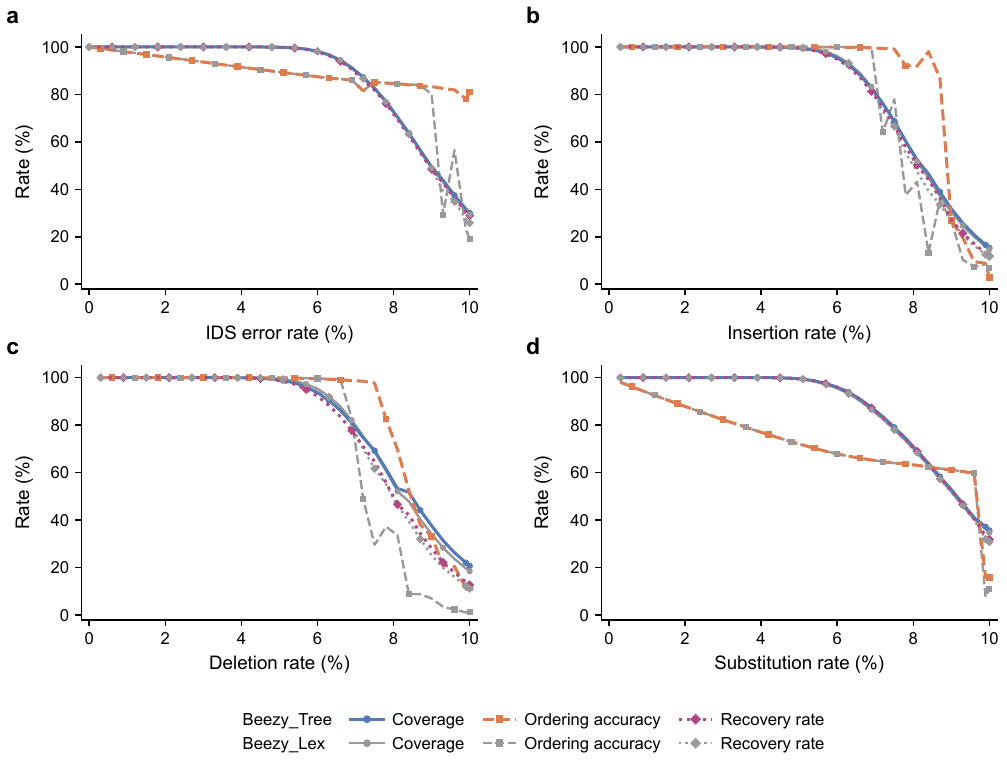}
\caption{\textbf{Comparison of ordering rules on label text under uniform errors.} \textbf{a--d}, Mixed IDS, isolated insertion, isolated deletion and isolated substitution errors, respectively. Curves show means across three paired repeats; curve styles are as in Supplementary Fig.~\ref{fig:ablation-image}. Experimental settings are described in Section~\ref{sec:ordering-ablation}.}
\label{fig:ablation-text-uniform}
\addcontentsline{toc}{subsection}{\protect\numberline{\thefigure}Ablation of ordering rules on label text under uniform errors}
\end{figure}

Tree feature ordering maintained higher ordering accuracy than lexicographic ordering over a range of insertion and deletion rates on the label text dataset (Supplementary Fig.~\ref{fig:ablation-text-uniform}b,c). At a uniform deletion rate of 7.5\%, tree feature and lexicographic ordering achieved coverage of 69.21\% and 68.75\%, respectively, but ordering accuracies of 97.75\% and 29.56\%. The two methods assigned similar numbers of positions, yet tree feature ordering placed the candidates more accurately; the corresponding data recovery rates were 64.68\% and 61.64\%. Its advantage in ordering accuracy persisted at every tested deletion rate from 7.2\% to 10\% in all three repeats. At 7.5\% insertion error, ordering accuracy was 99.15\%, compared with 77.94\% for lexicographic ordering. Under substitution errors, ordering accuracy remained similar over most of the sweep.

\begin{figure}[!htbp]
\centering
\includegraphics[width=\textwidth]{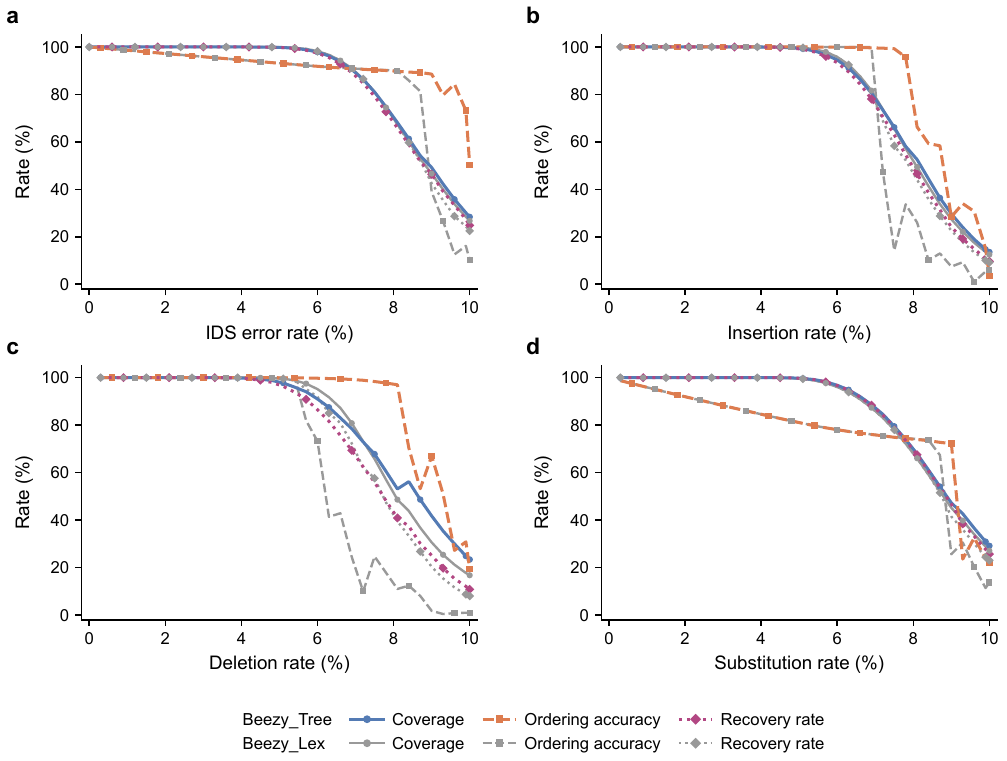}
\caption{\textbf{Comparison of ordering rules on label text with errors biased towards the payload start.} \textbf{a--d}, Mixed IDS, isolated insertion, isolated deletion and isolated substitution errors, respectively. Curves show means across three paired repeats; curve styles are as in Supplementary Fig.~\ref{fig:ablation-image}. Experimental settings are described in Section~\ref{sec:ordering-ablation}.}
\label{fig:ablation-text-front}
\addcontentsline{toc}{subsection}{\protect\numberline{\thefigure}Ablation of ordering rules on label text with errors biased towards the payload start}
\end{figure}

Concentrating errors towards the beginning of the payload revealed advantages in both ordering accuracy and data recovery for tree feature ordering (Supplementary Fig.~\ref{fig:ablation-text-front}). At 7.5\% insertion error, ordering accuracy was 99.24\% for tree feature ordering and 14.27\% for lexicographic ordering, with data recovery rates of 62.91\% and 58.34\%. Under deletion errors, the advantage in ordering accuracy covered every tested rate from 6.6\% to 10\% in all three repeats. At 9\% deletion error, ordering accuracy was 67.01\% for tree feature ordering and 1.75\% for lexicographic ordering, with data recovery rates of 25.12\% and 20.30\%, respectively. Mixed IDS errors also showed a recovery gain: at a total error rate of 9\%, tree feature ordering increased ordering accuracy from 38.97\% to 88.56\% and data recovery rate from 42.52\% to 46.34\%.

\begin{figure}[!htbp]
\centering
\includegraphics[width=0.9\textwidth]{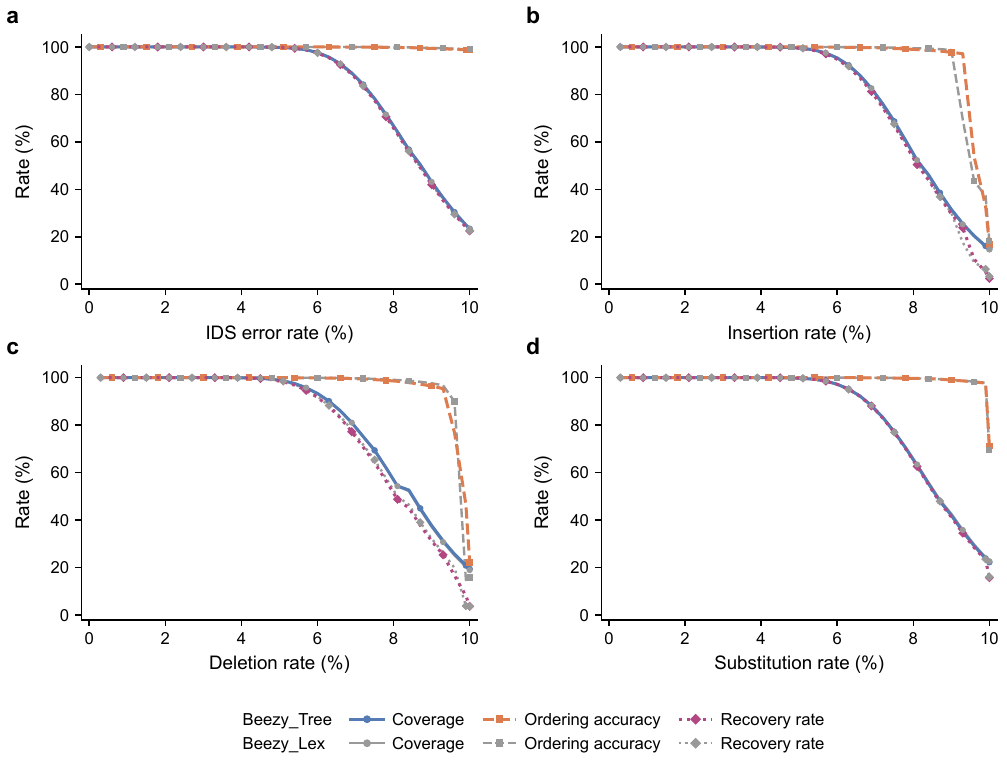}
\caption{\textbf{Comparison of ordering rules on image data.} \textbf{a--d}, Mixed IDS errors, isolated insertion, isolated deletion and isolated substitution, respectively. Coloured curves show \texttt{Beezy\_Tree}; grey curves show \texttt{Beezy\_Lex}. Solid lines with circles, dashed lines with squares and dotted lines with diamonds indicate coverage, ordering accuracy and data recovery rate, respectively. Curves show means across three paired repeats. Experimental settings are described in Section~\ref{sec:ordering-ablation}.}
\label{fig:ablation-image}
\addcontentsline{toc}{subsection}{\protect\numberline{\thefigure}Ablation of ordering rules on image data}
\end{figure}

\begin{figure}[!htbp]
\centering
\includegraphics[width=0.8\textwidth]{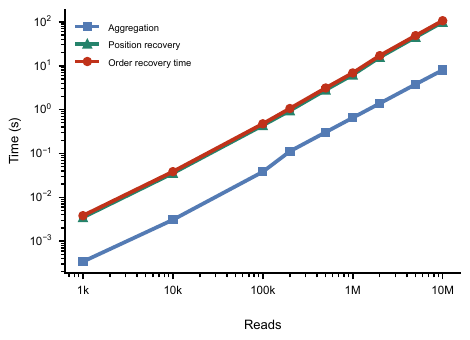}
\caption{\textbf{Components of order recovery time across input sizes.} Frequency aggregation, position recovery and total order recovery time. Both axes are logarithmic. Points show means from three randomized trials; error bars indicate the min--max range. Experimental settings are described in Section~\ref{sec:simulation-speed}.}
\label{fig:stage-time}
\addcontentsline{toc}{subsection}{\protect\numberline{\thefigure}Components of order recovery time}
\end{figure}

\begin{figure}[!htbp]
\centering
\includegraphics[width=\textwidth]{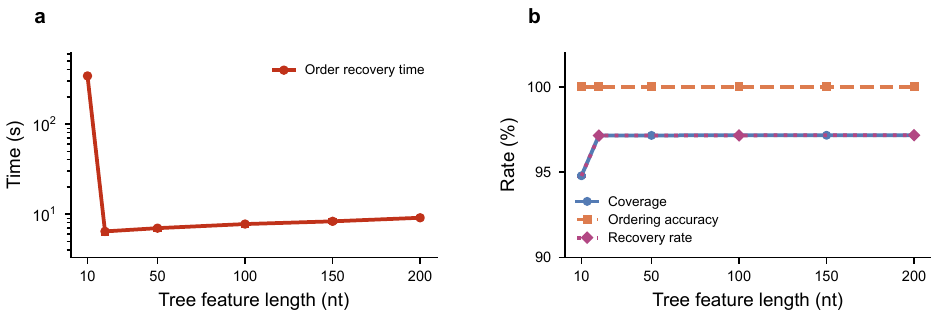}
\caption{\textbf{Effect of tree feature length on order recovery.} \textbf{a}, Order recovery time across extracted feature lengths, shown on a logarithmic time axis. \textbf{b}, Coverage, ordering accuracy and data recovery rate across extracted feature lengths. Points show means from three randomized trials. Error bars indicate the min--max range. Experimental settings are described in Section~\ref{sec:simulation-feature}.}
\label{fig:tree-length}
\addcontentsline{toc}{subsection}{\protect\numberline{\thefigure}Effect of tree feature length on order recovery}
\end{figure}

\begin{figure}[!htbp]
\centering
\includegraphics[width=0.9\textwidth]{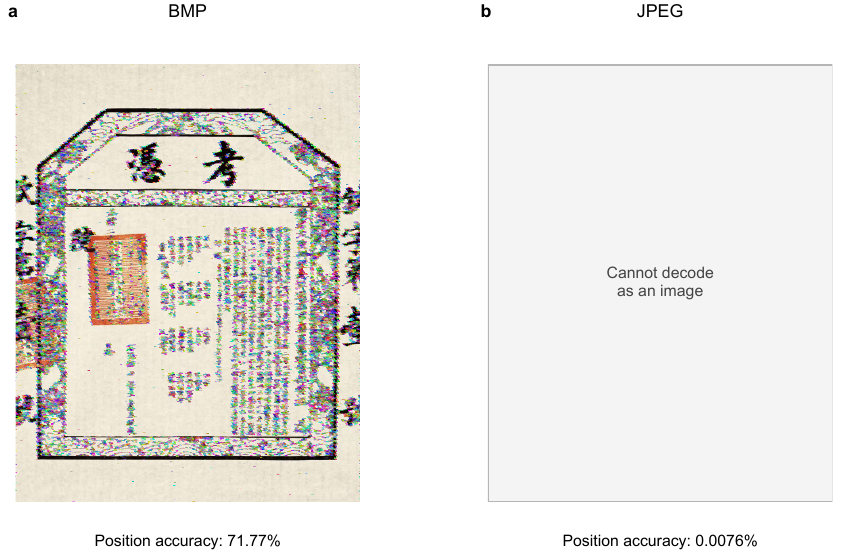}
\caption{Keyless reconstruction of BMP and JPEG. \textbf{a}, Partially recovered BMP image. \textbf{b}, Reconstructed JPEG file that could not be decoded as an image.}
\label{fig:keyless-images}
\addcontentsline{toc}{subsection}{\protect\numberline{\thefigure}BMP and JPEG keyless reconstruction}
\end{figure}

The two ordering rules yielded similar recovery performance on the image dataset (Supplementary Fig.~\ref{fig:ablation-image}). Across the sweep of mixed IDS errors, the differences between their mean coverage, ordering accuracy and data recovery rate did not exceed 0.34 percentage points. Performance also remained similar over most of the sweeps of individual error types. As insertion and deletion rates approached 10\%, both methods showed a sharp loss of ordering accuracy. Tree feature ordering thus retained recovery performance similar to lexicographic ordering over most tested conditions on the image dataset, while improving ordering accuracy and data recovery under the conditions with insertion, deletion and mixed errors identified above for the label text.

\section{Convolutional coding and file recovery simulations}\label{note:coded-recovery}

\subsection{Codebook construction for the convolutional inner code}
\label{sec:trellis-definition}
\textbf{State and output.} The constrained convolutional inner code is represented by a trellis, with each transition taking two input nucleotides and producing four output nucleotides. The state records the previous input pair $q$; after encoding the current pair $u$, the state becomes $u$. To construct the output, each nucleotide is labelled by two bits $(g,\ell)$, with $A=(0,0)$, $T=(0,1)$, $G=(1,0)$ and $C=(1,1)$. The bit $g$ distinguishes GC bases from AT bases, while $\ell$ distinguishes the two bases within each group. These labels describe the codebook; source bytes are mapped to nucleotides as specified in Methods. For each input pair, $g(q),g(u)\in\{0,1\}^2$ collect the GC indicators, and $\ell(q),\ell(u)\in\{0,1\}^2$ collect the other bits. The four output GC indicators are read from matrix $U$, using $g(q)$ to select the row and $g(u)$ to select the column. Rows and columns both follow the order $(0,0),(1,0),(0,1),(1,1)$.

\begin{equation}\label{eq:trellis-gc-table}
U=\begin{pmatrix}
1010&0110&1001&1101\\
0101&1001&0110&0010\\
1001&1010&0101&0110\\
0110&0101&1010&1001
\end{pmatrix}.
\end{equation}
The other four output bits are obtained by multiplying $G$ by the column vector $v=(g(q),\ell(q),g(u),\ell(u))^{\mathsf T}$ of eight bits. Arithmetic is over $\mathrm{GF}(2)$, so addition is XOR, with

\begin{equation}\label{eq:trellis-lower-matrix}
G=\begin{pmatrix}
0&0&0&1&1&0&0&0\\
1&0&1&1&1&0&1&0\\
0&0&0&1&0&1&1&1\\
0&1&0&0&1&1&1&0
\end{pmatrix}.
\end{equation}
Each output GC indicator is paired with the corresponding bit of $Gv$ and mapped back to a nucleotide, giving the output $o(q,u)$. Together, $U$ and $G$ define all $16\times16$ state transitions and their outputs. Encoding starts in state $AA$ and ends with an additional input pair $AA$.

\textbf{Sequence constraints.} The GC indicators determine both local GC content and an upper bound on homopolymer length. We enumerate the $4^5$ possible sequences of five GC bit pairs, which specify four consecutive transitions. Their outputs form 16 GC indicators, within which windows of length 12 are examined at starting offsets 0--3. All 4,096 windows contain 4--8 ones, and no run of identical GC indicators exceeds four. Any 12 nt window intersects at most four outputs, so the enumeration covers every possible window alignment. The resulting sequences contain 4--8 GC bases per 12 nt window and have homopolymers no longer than 4 nt.

\subsection{BCJR channel likelihoods and recursions}
\label{sec:bcjr-definition}
\textbf{Channel probabilities.} BCJR decoding combines the trellis constraints with probabilities of IDS errors to infer the input sequence from a read. Let $p_i,p_d,p_s$ denote the insertion probability, deletion probability and substitution probability conditional on a base not being deleted. Each source nucleotide can be preceded by at most one inserted base, chosen uniformly from the four bases. A source nucleotide that is not deleted may be substituted by one of the other three bases, also with equal probability. For a source base $a$, define $Q(b\mid a)=1-p_s$ if $b=a$ and $Q(b\mid a)=p_s/3$ otherwise. These events produce zero, one or two observed bases, with probabilities

\begin{align}\label{eq:bcjr-emissions}
 w_a(\epsilon)&=(1-p_i)p_d,\\
w_a(b)&=(1-p_i)(1-p_d)Q(b\mid a)+p_i p_d/4,\\
w_a(b_1b_2)&=p_i(1-p_d)Q(b_2\mid a)/4.
\end{align}
The probability $w_a(b)$ for one base includes two possibilities: the source base is observed without an insertion, or it is deleted and an inserted base is observed instead.

\textbf{Alignment and joint state.} Insertions and deletions shift read positions relative to the encoded sequence, so decoding tracks both the trellis state and this displacement. A payload of $P$ nucleotides and the 4 nt header give $T=(P+4)/2$ input pairs. Including termination, there are $T+1$ transitions and the encoded length is $L=4(T+1)$. Write the observed read as $y_1\cdots y_m$. After $t$ transitions, the joint state is $z_t=(q_t,d_t)$, where $q_t$ records the previous input pair. The displacement $d_t$ is the number of read bases accounted for minus the $4t$ bases emitted by the encoder. A transition from $(q,d)$ to $(u,d')$ aligns $o(q,u)$ with the read segment $y_{4t+d+1}\cdots y_{4(t+1)+d'}$. Its likelihood $W_t(q,u,d,d')$ sums the probabilities of the possible alignments, each obtained by multiplying the corresponding probabilities in Eq.~\eqref{eq:bcjr-emissions}. The displacement is restricted to $[\min(0,m-L)-3,\max(0,m-L)+3]$, spanning the initial and final displacements with a margin of three bases. This bound also applies immediately after an insertion, and the number of read bases accounted for must remain within $0,\ldots,m$.

\textbf{Forward and backward recursions.} Before termination ($t<T$), all 16 input pairs have equal prior probability $a_t(u)=1/16$. At $t=T$, the termination pair $u=AA$ has probability one. Combining the input prior and branch likelihood gives $\gamma_t((q,d),(u,d'))=a_t(u)W_t(q,u,d,d')$. The forward quantity $\alpha_t$ accumulates probabilities from the start to the current state, while $\beta_t$ accounts for the remaining read through termination. They satisfy

\begin{align}\label{eq:bcjr-recursions}
 \alpha_{t+1}(z')&=\sum_z\alpha_t(z)\gamma_t(z,z'),\\
\beta_t(z)&=\sum_{z'}\gamma_t(z,z')\beta_{t+1}(z').
 \end{align}
The initial state is $AA$ with zero displacement, giving $\alpha_0(AA,0)=1$. At termination, the state is $AA$ and the whole read has been accounted for, giving $\beta_{T+1}(AA,m-L)=1$. All other boundary values are zero. Combining the forward, transition and backward probabilities gives the posterior for each input pair other than termination,

\begin{equation}\label{eq:bcjr-pair-posterior}
\Pr(u_t=u\mid y)\propto\sum_{q,d,d'}\alpha_t(q,d)\gamma_t((q,d),(u,d'))\beta_{t+1}(u,d').
\end{equation}
Summing the pair posterior over the other nucleotide gives a marginal posterior for each of the two positions. The nucleotide with the highest marginal probability is selected at each position, and the termination pair is removed to obtain the decoded header and payload. Probability calculations use logarithms and log-sum-exp to avoid numerical underflow. In simulations, $p_i,p_d,p_s$ are supplied from the corresponding channel condition.

\subsection{Evaluation of BCJR error correction performance}
Figure~2g compares error rates before and after BCJR decoding using 96,055 reference sequences at $100\times$ depth, comprising 9,605,500 reads. Simulated insertion, deletion and substitution rates are 1.2\%, 6.2\% and 2.6\%, respectively. Each BCJR output is globally aligned to its reference sequence of 48 nt using Levenshtein distance with unit insertion, deletion and substitution costs. Error rates are calculated by dividing the corresponding edit counts by the total reference sequence length.

After decoding, insertion, deletion and substitution rates were 0.965\%, 0.965\% and 3.386\%, giving a total error rate of 5.315\%. Equal insertion and deletion counts follow from the equal lengths of decoded and reference sequences. The fraction of fully correct reads increased from 0.004\% before decoding to 48.79\% after decoding, providing correct sequences of fixed length for order recovery.

\subsection{Sequencing Depth and File Recovery}
The file recovery experiment (Fig.~2h) includes 87,322 data strands and 8,733 RS parity strands. Reads are generated at $100\times$ depth with a total IDS error rate of 10\%, using the same proportions of error types as the BCJR experiment. Three random samplings of these reads evaluate depths of $7$, $9$, $10$, $11$, $12$, $14$, $15$, $16$, $17$, $18$, $19$, $20$, $25$, $30$ and $50\times$; the $100\times$ endpoint uses all reads. Coverage and ordering accuracy are calculated before RS decoding, and data recovery rate is calculated after RS decoding.

Despite a mean data recovery rate of 99.53\%, none of the three trials recovered the file exactly at $9\times$ depth. Exact file recovery was achieved in two trials at $10\times$ and in all three at $11\times$. RS decoding corrected residual strand errors and recovered unassigned positions as erasures, increasing data recovery rate above coverage before RS decoding.

\section{Sequencing data processing and recovery evaluation}\label{sec:sequencing-processing}
\textbf{Information density of the synthesized pool.} The 960,534~B file was stored in 96,055 strands. Including the headers and error correction redundancy, net density was 0.8~bit/nt for the 100~nt encoded inserts and 0.62~bit/nt for the full 129~nt strands including both primer binding sites.

\textbf{Sequence composition.} GC content and maximum homopolymer length were calculated for all designed inserts and 65,402,361 merged reads containing only A, C, G and T. Every occurrence of duplicate reads was included in these distributions.

\textbf{Read preprocessing.} The dataset contained 66,127,110 pairs of 150 nt reads. Filtering and merging with fastp 0.24.0~\cite{supp-chen2018fastp}, using default settings with merging enabled, yielded 65,893,682 reads. Cutadapt 5.2~\cite{supp-martin2011cutadapt} extracted storage inserts between the left boundary \texttt{TTCTGAGCGAATAGGAGTCCTCGCACCAGCGTGT} and the right boundary \texttt{CACTGCGGCTCCTCA}. Both boundaries were required, with minimum overlaps of 34 and 15 nt, respectively, a maximum matching error rate of 0.1 and insertions and deletions allowed. Forward and reverse complement orientations were searched to orient the extracted inserts consistently. Inserts of at least 1 nt containing only unambiguous bases were selected, yielding 18,191,190 reads. Insert lengths were determined by the two boundaries. Trimming removed unique molecular identifiers (UMIs) and other flanking sequences, with every occurrence of duplicate reads included in subsequent analyses.

\textbf{Coverage and error analysis.} For Fig.~3c, trimmed reads were aligned to the 96,055 designed sequences of 100 nt with Bowtie~2 2.5.5~\cite{supp-langmead2012bowtie2}, using \texttt{--end-to-end --very-sensitive}. One primary alignment per mapped read was counted, giving 17,893,945 alignments without a mapping quality filter. Depth for each design was the number of reads assigned to it, including duplicates. Substitution rate was calculated as substituted bases divided by aligned reference--query base pairs. Insertion and deletion rates were calculated as inserted or deleted bases divided by spanned reference bases, defined as aligned base pairs plus deleted bases. Unmapped reads and uncovered reference ends were excluded from these denominators. The distribution of merged reads was obtained from BWA alignments to 129 nt references and included supplementary alignments.

Read quality, estimated fragment lengths and base composition of the merged reads are shown in Supplementary Figs.~\ref{fig:wet-read-quality}--\ref{fig:wet-merged-composition}. Error frequencies by position in the trimmed reads are shown in Supplementary Fig.~\ref{fig:wet-positional-errors}.

\textbf{Subsampling and recovery.} Preprocessed reads were sampled uniformly without replacement in three independent repeats from the same sequencing pool. Sequencing depth was the number of sampled reads divided by the number of designed strands. Each sample underwent inner decoding, read aggregation, order recovery and outer decoding. Coverage was calculated before RS decoding, and data recovery rate was calculated after RS decoding by comparing reconstructed bytes with the source file at their original positions. Figure~3e shows reconstructed images from one sampling series.

\textbf{Ordering accuracy from alignment.} Source identification used Bowtie~2 alignments with a defined mapping quality of at least 20 and no reported alternative alignment scoring as well as or better than the selected alignment. Supporting reads meeting these criteria were included in the evaluation. For each read supporting an assigned candidate, the recovered position was compared with the original position of its source design. Among these supporting reads whose source designs could be identified, ordering accuracy was the fraction placed correctly. Reference alignments were used only to calculate ordering accuracy and did not guide decoding.

\section{Nucleotide requirements, capacity bounds and retrieval key overhead}

\subsection{Nucleotide requirements and storage capacity analysis}\label{note:index-capacity}
DNA storage cost is measured by the total number of nucleotides and the number required per source byte. Digital retrieval key size is measured in bytes (Section~\ref{note:information}).

\subsubsection{Calculation of strand counts and index lengths}
Let $F$ denote the source data size in bytes, $\ell_0$ the strand length before coding in nucleotides and $h=4$~nt the Beezy header length before inner coding. The model excludes primers, adapters and error correction redundancy. At two bits per payload nucleotide, each byte requires four nucleotides, giving a conversion factor of $c=4$~nt/B and a total payload of $cF$ nucleotides. In an explicit indexing scheme, an index of length $i$ leaves $\ell_0-i$ nucleotides per strand for data. The required strand count is therefore $\lceil cF/(\ell_0-i)\rceil$. An index of $i$ nt provides $4^i$ possible addresses, which must be sufficient to distinguish all required strands. Increasing the index length enlarges the address space but reduces the payload per strand, so the strand count and index length must be determined together.

For a given data size and strand length, the minimum index length required by the explicit indexing scheme is

\begin{equation}\label{eq:feasible-index}
i(F,\ell_0)=\min\left\{j\in\{0,\ldots,\ell_0-1\}:\ 4^j\geq\left\lceil\frac{cF}{\ell_0-j}\right\rceil\right\}.
\end{equation}
Beezy uses an external retrieval key to record the one-to-one correspondence between positions in tree order and original positions, retaining a 4~nt header of fixed length comprising one check nucleotide and three nucleotides encoding the cyclic rank. The header length does not increase with the strand count, leaving $\ell_0-h$ nucleotides per strand for payload. The two schemes then require

\begin{equation}\label{eq:strand-counts}
N_{\mathrm{index}}=\left\lceil\frac{cF}{\ell_0-i}\right\rceil,\qquad
N_{\mathrm{Beezy}}=\left\lceil\frac{cF}{\ell_0-h}\right\rceil.
\end{equation}

\subsubsection{Nucleotide requirements and relative savings}\label{note:nucleotide-requirements}
Using the strand counts derived above and counting each strand at length $\ell_0$, let $T_{\mathrm{index}}$ and $T_{\mathrm{Beezy}}$ denote the total nucleotide counts (in nt) required by explicit indexing and Beezy, respectively. These counts and the relative reduction are given by

\begin{equation}\label{eq:dna-saving}
T_{\mathrm{index}}=\ell_0 N_{\mathrm{index}},\qquad T_{\mathrm{Beezy}}=\ell_0 N_{\mathrm{Beezy}},\qquad
\eta_{\mathrm{save}}=\frac{T_{\mathrm{index}}-T_{\mathrm{Beezy}}}{T_{\mathrm{index}}}.
\end{equation}
Main Fig.~4a uses $\ell_0=48$~nt, while Fig.~4b covers strand budgets from 48 to 160~nt in 1~nt increments. Calculations cover source data sizes from 1~kB to 1~PB. For 1~PB of data ($F=10^{15}$~B) at $\ell_0=48$~nt, explicit indexing requires $i=24$~nt. Explicit indexing and Beezy require $1.67\times10^{14}$ and $9.09\times10^{13}$ strands, respectively, corresponding to total nucleotide requirements of $8\times10^{15}$~nt (8.00~nt/B) and $4.36\times10^{15}$~nt (4.36~nt/B). For the same 1~PB of data, the relative reductions at 48, 96 and 160~nt are 45.45\%, 20.65\% and 12.18\%, respectively.

Ignoring the rounding of strand counts gives $\eta_{\mathrm{save}}\approx(i-h)/(\ell_0-h)$. For a given positive difference $i-h$, shorter strands yield a larger relative reduction. Integer increases in $i$ account for the steps in the curves. Under this approximation, when the explicit index is longer than Beezy's fixed header, shortening the positioning field leaves more space for payload and reduces the nucleotide requirement.

Retrieval key storage is quantified in Section~\ref{note:information}.

\subsubsection{Theoretical storage capacity of the compared schemes}\label{note:capacity-comparison}
Main Table~1 compares how the reported configurations allocate strand length to positioning information, payload and redundancy within strands. Sequence lengths exclude primers and adapters. The capacity bounds are calculated from the available index or seed values, or distinct payload sequences, using each scheme's data mapping. These combinatorial counts omit outer code redundancy, sequence screening and decoding constraints. The synthesized counts in the table refer to designed oligo species, including parity strands.

Song et al. allocate 16~nt to the index, 140~nt to data and 8~nt to checking~\cite{supp-song2022}. The $4^{16}$ index values and 35~B per strand give a capacity bound of $35\times4^{16}$~B, or 140~GiB. Antkowiak et al. use a 12~nt index, a 42~nt data region and 6~nt of redundancy within strands~\cite{supp-antkowiak2020}; the corresponding bound is $(42/4)\times4^{12}$~B, or 168~MiB. Here, MiB and GiB denote $2^{20}$~B and $2^{30}$~B, respectively.

DNA Fountain uses a 32-bit seed, encoded in 16~nt, to specify the source segments combined into each droplet. Each strand contains 32~B of droplet data in 128~nt and 8~nt of error correction redundancy. Multiplying the $2^{32}=4^{16}$ seed values by 32~B gives the 128~GiB bound imposed by the seed space in Table~1. For this seed length, the original implementation reports support for files up to approximately 500~MB~\cite{supp-erlich2017}.

The yin--yang codec (YYC) maps two binary segments into one DNA strand, with each nucleotide jointly encoding one bit from each segment~\cite{supp-ping2022}. Each segment contains 128 data bits, a 16-bit address and 16 error correction bits, yielding a 160~nt strand after pairing. Thus, the 16~nt positioning region encodes two 16-bit addresses, and the address space for individual source segments is $2^{16}=4^8$. With unique addresses for source segments, the capacity bound is $2^{16}\times(128/8)$~B, or 1~MiB. Pairing source segments with one another gives $2^{15}$ strands at this bound; pairing each with an auxiliary segment that carries no source data can require $2^{16}$ strands, the bound on the number of strands listed in Table~1.

For Siyuan Code (SYC), the reported in vitro configuration uses a 16-bit index and 216 data bits, or 27~B, per data strand~\cite{supp-li2026siyuan}. The corresponding bounds for addresses of fixed length in Main Table~1 are

\begin{equation}\label{eq:syc-capacity-bound}
N_{\mathrm{SYC}}\leq 2^{16}=65{,}536,\qquad
B_{\mathrm{SYC}}\leq 27\times 2^{16}\,\mathrm{B}
=1{,}769{,}472\,\mathrm{B}=1.6875\,\mathrm{MiB}.
\end{equation}
SYC jointly encodes the data, index and a 24-bit checksum in a 134~nt region. The 170~nt synthesized strand includes two 18~nt primers. The index and data are not assigned separate fixed nucleotide intervals, so their lengths in Main Table~1 are given in bits. As for the other entries that use addresses, the capacity bound omits outer code redundancy and applies to the index length listed in the table. Choosing a longer index changes this bound.

Beezy records the correspondence between tree order and original positions in an external retrieval key, leaving a fixed 4~nt header within each strand. For a payload of length $p$ before inner coding, the strand length is $\ell_0=p+4$ before inner coding and $\ell=\ell_0+r$ after inner coding and termination, where $r$ is the additional length introduced by these operations. Thus, $p=\ell-4-r$. The calculations of nucleotide requirements in Section~\ref{note:nucleotide-requirements} omit error correction redundancy and take $r=0$. Without sequence constraints, a $p$-nt payload has $4^p$ possible sequences. Counting distinct payloads, with two input bits per nucleotide, gives

\begin{equation}\label{eq:beezy-capacity-bound}
4^p\times\frac{2p}{8}\,\mathrm{B}
=4^p\times\frac{p}{4}\,\mathrm{B}
=p\,4^{p-1}\,\mathrm{B}.
\end{equation}
The counting bound for Beezy therefore depends on the payload sequence space rather than a separate address field within each strand. Increasing the strand count does not require a longer header, preserving strand space for payload. The associated retrieval key storage requirement is quantified in Section~\ref{note:information}.

\subsection{Retrieval key cost and redundancy within strands}\label{note:information}
\subsubsection{Storage requirement of the retrieval key}
The retrieval key records the original strand identifiers in tree order, allowing the decoder to restore the original order. For $N_{\mathrm{Beezy}}$ strands, the key represents a permutation of the integers from 0 to $N_{\mathrm{Beezy}}-1$. Each identifier is stored in a binary field of $w=\lceil\log_2N_{\mathrm{Beezy}}\rceil$ bits, giving a key size $S$ in bytes of

\begin{equation}\label{eq:key-size}
S=\left\lceil\frac{N_{\mathrm{Beezy}} w}{8}\right\rceil.
\end{equation}
Figure~\ref{fig:key-size} shows the calculated key sizes for source data sizes from 1~kB to 1~PB, at strand lengths before coding of 48, 96 and 160~nt. After the 4~nt header is accounted for, the payload lengths are 44, 92 and 156~nt, corresponding to 11, 23 and 39~B per strand without coding redundancy. Equation~\ref{eq:key-size} reproduces the packed permutation sizes measured for all 15 conditions from 1~kB to 10~MB and is used throughout the extended range.

\subsubsection{Combined indexing overhead}
Beezy reduces positioning fields within strands at the cost of storing a retrieval key on a computer. To compare the positioning information represented in the two media, we express fields within strands in equivalent bytes using $c=4$~nt/B. Combined indexing overhead is the sum of this equivalent size and the digital key size, relative to the source data size $F$.

Let $\ell$ be the strand length after encoding within each strand, excluding primers and adapters, and $r=\ell-\ell_0$ the added redundancy in nucleotides. For Beezy, $\ell_0=p+h$ and $\ell=p+h+r$. The code rate is $R_{\mathrm{in}}=\ell_0/\ell$, and the ratio of the length after coding to that before coding is $\alpha=1/R_{\mathrm{in}}$. Assuming that coding increases the lengths of both payloads and positioning fields by this factor while strand counts remain fixed, the combined indexing overheads are

\begin{equation}\label{eq:overheads}
\eta_{\mathrm{Beezy}}=\frac{S+\alpha N_{\mathrm{Beezy}}h/c}{F},\qquad
\eta_{\mathrm{index}}=\frac{\alpha N_{\mathrm{index}}i/c}{F}.
\end{equation}
The digital retrieval mapping requires additional storage, whose size relative to the source data depends on data size and payload length per strand. When digital mapping and positioning fields within strands are considered together, Beezy has lower combined indexing overhead than explicit indexing at 1~PB for 48 and 96~nt strands without coding redundancy ($R_{\mathrm{in}}=1$), while the overheads for 160~nt strands are similar (Fig.~\ref{fig:indexing-overhead}a and Table~\ref{tab:overhead}).

\subsubsection{Indexing overhead with coding redundancy}
In the experimental configuration, coding increases the strand length from 48~nt to 100~nt, or 2.08 times the length before coding. We approximate this ratio by $\alpha=2$ ($R_{\mathrm{in}}=0.5$). Source data and strand counts remain unchanged. Under this assumption, the nucleotide requirements of conventional indices and Beezy headers double, whereas the digital key size remains fixed. Coding redundancy therefore increases the savings from shortening positioning fields within strands without increasing the storage requirement of the retrieval key.

The stacked components in Main Fig.~4c are calculated by separating the positioning fields before coding from the redundancy added to protect them. Expanding Eq.~\ref{eq:overheads} gives

\begin{equation*}
\begin{aligned}
\eta_{\mathrm{Beezy}}&=\underbrace{\frac{S}{F}}_{\text{digital key}}+\underbrace{\frac{N_{\mathrm{Beezy}}h}{cF}}_{\text{header}}+\underbrace{\frac{(\alpha-1)N_{\mathrm{Beezy}}h}{cF}}_{\text{header redundancy}},\\
\eta_{\mathrm{index}}&=\underbrace{\frac{N_{\mathrm{index}}i}{cF}}_{\text{index}}+\underbrace{\frac{(\alpha-1)N_{\mathrm{index}}i}{cF}}_{\text{index redundancy}}.
\end{aligned}
\end{equation*}
For $F=10^{15}$~B, $\ell_0=96$~nt and $R_{\mathrm{in}}=0.5$, each Beezy payload contains $(96-4)/4=23$~B, giving $N_{\mathrm{Beezy}}=\lceil F/23\rceil$. Each identifier occupies 46~bits, so Eq.~\ref{eq:key-size} gives a digital key contribution of 25.00\% of the source data size. The header term $N_{\mathrm{Beezy}}h/(cF)$ contributes approximately 4.35\%. Since $\alpha-1=1$, its coding redundancy contributes the same amount. With a 23~nt explicit index, the payload is $(96-23)/4=18.25$~B per strand and $N_{\mathrm{index}}=\lceil F/18.25\rceil$, giving approximately 31.51\% each for the index and its coding redundancy. Component percentages are obtained by multiplying the terms above by 100\%, and combined overheads are summed before rounding.

\clearpage
\section*{Supplementary Figures}
\addcontentsline{toc}{section}{Supplementary Figures}

\begin{figure}[!htbp]
\centering
\includegraphics[width=0.9\textwidth]{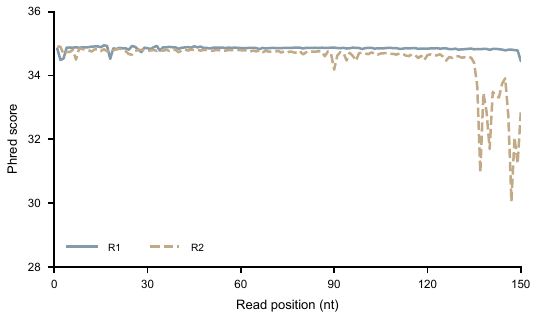}
\caption{\textbf{Quality of paired-end reads.} Mean Phred scores along the original R1 and R2 reads before filtering.}
\label{fig:wet-read-quality}
\addcontentsline{toc}{subsection}{\protect\numberline{\thefigure}Quality of paired-end reads}
\end{figure}

\begin{figure}[!htbp]
\centering
\includegraphics[width=0.9\textwidth]{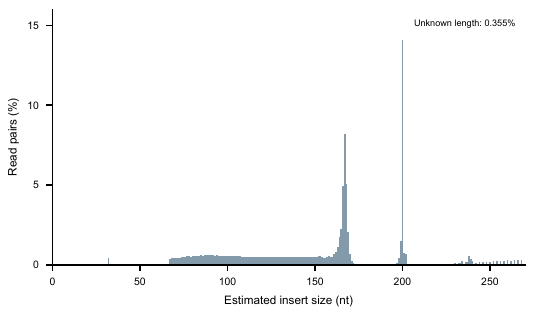}
\caption{\textbf{Estimated fragment length distribution.} Lengths estimated by fastp from paired-end overlap, shown as percentages of read pairs used for estimation; 0.355\% had undetermined lengths.}
\label{fig:wet-insert-size}
\addcontentsline{toc}{subsection}{\protect\numberline{\thefigure}Estimated fragment length distribution}
\end{figure}

\begin{figure}[!htbp]
\centering
\includegraphics[width=0.9\textwidth]{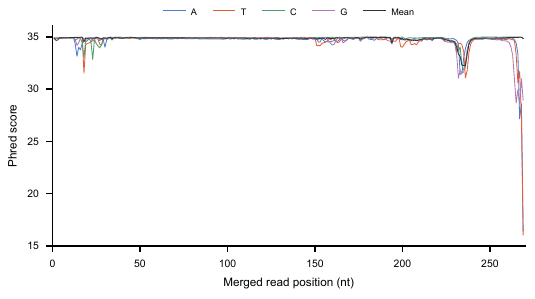}
\caption{\textbf{Quality of merged reads.} Mean Phred scores by position for A, T, C and G, together with the overall mean, after merging and filtering and before insert extraction.}
\label{fig:wet-merged-quality}
\addcontentsline{toc}{subsection}{\protect\numberline{\thefigure}Quality of merged reads}
\end{figure}

\begin{figure}[!htbp]
\centering
\includegraphics[width=0.9\textwidth]{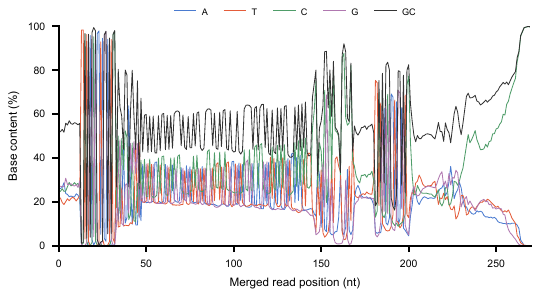}
\caption{\textbf{Base composition of merged reads.} A, T, C, G and GC content by position in the same reads as Supplementary Fig.~\ref{fig:wet-merged-quality}.}
\label{fig:wet-merged-composition}
\addcontentsline{toc}{subsection}{\protect\numberline{\thefigure}Base composition of merged reads}
\end{figure}

\begin{figure}[!htbp]
\centering
\includegraphics[width=0.9\textwidth]{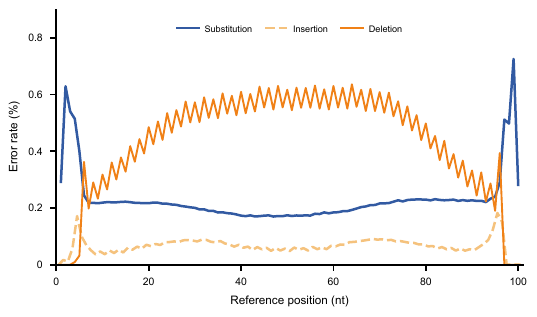}
\caption{\textbf{Errors by position in trimmed reads.} Substitution, insertion and deletion rates, calculated as the number of error bases at each position divided by the total number of aligned reads and expressed as percentages. Insertions are plotted between reference bases.}
\label{fig:wet-positional-errors}
\addcontentsline{toc}{subsection}{\protect\numberline{\thefigure}Errors by position in trimmed reads}
\end{figure}

\begin{figure}[!htbp]
\centering
\includegraphics[width=0.9\textwidth]{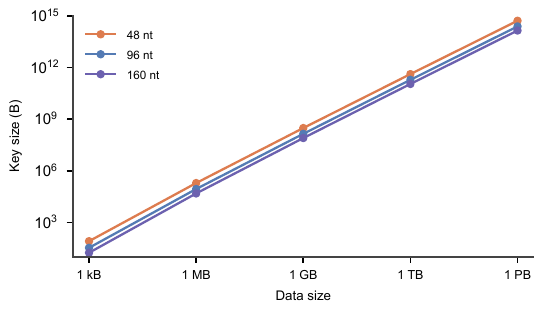}
\caption{Compact retrieval key size. The curves show the storage required for retrieval permutations stored as binary identifiers of fixed width, calculated using Eq.~\ref{eq:key-size} for source data from $10^3$ to $10^{15}$~B. Strand lengths before coding are 48, 96 and 160~nt, including the fixed 4~nt header, without error correction redundancy.}
\label{fig:key-size}
\addcontentsline{toc}{subsection}{\protect\numberline{\thefigure}Compact retrieval key size}
\end{figure}

\begin{figure}[!htbp]
\centering
\includegraphics[width=\textwidth]{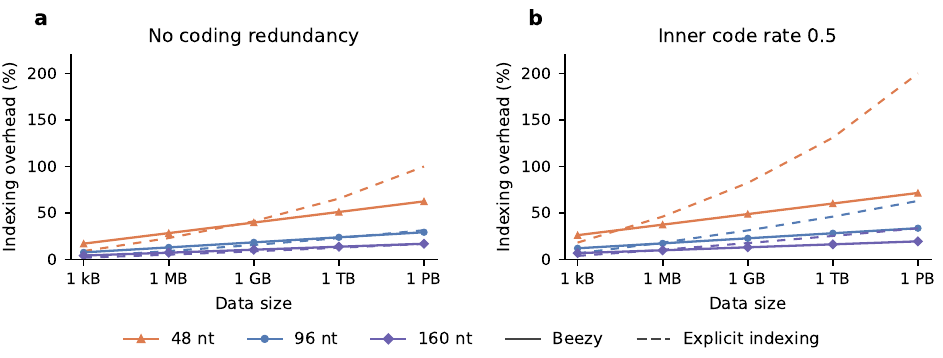}
\caption{\textbf{Combined indexing overhead at two inner code rates.} Colours indicate strand length before coding. Solid lines show Beezy and dashed lines show explicit indexing. Nucleotide counts are converted to equivalent bytes at 4~nt/B, and overhead is expressed as a percentage of source data size. \textbf{a}, No coding redundancy. Beezy's overhead includes the retrieval key and the 4~nt header on each strand. Explicit indexing includes the index fields within strands. \textbf{b}, Inner code rate 0.5. Calculations use Eq.~\ref{eq:overheads} with $\alpha=2$ and the same source data and strand counts as in \textbf{a}. Coding doubles the lengths of both payloads and positioning fields, while retrieval key sizes remain unchanged. At 1~PB, Beezy has lower combined overhead for all three strand lengths.}
\label{fig:indexing-overhead}
\addcontentsline{toc}{subsection}{\protect\numberline{\thefigure}Combined indexing overhead at two inner code rates}
\end{figure}
\FloatBarrier
\section*{Supplementary Tables}
\addcontentsline{toc}{section}{Supplementary Tables}
\begin{table}[!ht]
\centering
\caption{Position accuracy based on basic format information (\%). Experiments were repeated with three different random seeds ($n=3$). Values are means and sample standard deviations; the search limit was 30~min.}
\label{tab:basic-attacks}
\addcontentsline{toc}{subsection}{\protect\numberline{\thetable}Position accuracy based on basic format information}
\small
\begin{tabular*}{\textwidth}{@{\extracolsep{\fill}}lrrrrr@{}}
\toprule
 & & \multicolumn{2}{c}{Random guessing} & \multicolumn{2}{c}{Structure attack}\\
\cmidrule(lr){3-4}\cmidrule(l){5-6}
Format & Source size (B) & Mean & SD & Mean & SD\\
\midrule
WAV & 320,684 & 0 & 0 & 99.02 & 0\\
BMP & 960,534 & $7.63\times10^{-4}$ & $6.6\times10^{-4}$ & 71.78 & $6.1\times10^{-3}$\\
TXT & 6,695 & 0.16 & 0.16 & 19.1 & 1.3\\
PDF & 2,071,802 & $3.54\times10^{-4}$ & $3.1\times10^{-4}$ & 0.91 & $3.1\times10^{-4}$\\
MP3 & 80,928 & $9.06\times10^{-3}$ & $7.8\times10^{-3}$ & 0.0317 & $7.8\times10^{-3}$\\
PNG & 392,694 & $2.8\times10^{-3}$ & $4.9\times10^{-3}$ & $8.4\times10^{-3}$ & 0\\
JPEG & 145,358 & $5.05\times10^{-3}$ & $4.4\times10^{-3}$ & $2.52\times10^{-3}$ & $4.4\times10^{-3}$\\
MP4 & 17,520,898 & $6.28\times10^{-5}$ & $6.3\times10^{-5}$ & 0 & 0\\
\bottomrule
\end{tabular*}
\end{table}

\begin{table}[!ht]
\centering
\caption{Recovery with additional file information or a language prior. Experiments were repeated with three different random seeds ($n=3$). Position accuracies are means; exact recovery is reported as the number of repeats that recovered every byte correctly. Search limits were 30~min for attacks using file information and 3~min for TXT with the language prior.}
\label{tab:extended-attacks}
\addcontentsline{toc}{subsection}{\protect\numberline{\thetable}Recovery with additional file information or a language prior}
\small
\begin{tabular}{llrr}
\toprule
Format & Additional information & Mean position accuracy (\%) & Exact recovery\\
\midrule
BMP & Header (54~B) & 71.76 & 0/3\\
JPEG & Prefix (623~B) & 0.0101 & 0/3\\
PNG & Prefix (33~B) & $2.8\times10^{-3}$ & 0/3\\
PDF & Prefix (15~B) & 0.913 & 0/3\\
WAV & Header (44~B) & 99.02 & 0/3\\
MP3 & Prefix (4~B) & 0.0408 & 0/3\\
MP4 & Metadata (31,451~B) & $6.29\times10^{-5}$ & 0/3\\
TXT & Generic language prior & 100 & 3/3\\
\bottomrule
\end{tabular}
\end{table}

\begin{table}[!ht]
\centering
\caption{Calculated indexing overhead for 10~MB, 1~GB, 1~TB and 1~PB source data. $F$ is the source data size and $\ell_0$ is the length budget before coding; percentages are relative to source bytes.}
\label{tab:overhead}
\addcontentsline{toc}{subsection}{\protect\numberline{\thetable}Indexing overhead from 10 MB to 1 PB}
\begingroup
\fontsize{9}{11}\selectfont
\renewcommand{\arraystretch}{1.25}
\begin{tabular*}{\textwidth}{@{\extracolsep{\fill}}lrrrrrr@{}}
\toprule
 & & & \multicolumn{2}{c}{$R_{\mathrm{in}}=1$} & \multicolumn{2}{c}{$R_{\mathrm{in}}=0.5$}\\
\cmidrule(lr){4-5}\cmidrule(l){6-7}
$F$ & $\ell_0$ (nt) & $S$ (B) & $\eta_{\mathrm{Beezy}}$ & $\eta_{\mathrm{index}}$ & $\eta_{\mathrm{Beezy}}$ & $\eta_{\mathrm{index}}$\\
\midrule
10 MB & 48 & $2.27\times10^6$ & 31.82\% & 29.73\% & 40.91\% & 59.46\%\\
 & 96 & $1.03\times10^6$ & 14.67\% & 11.63\% & 19.02\% & 23.26\%\\
 & 160 & $5.77\times10^5$ & 8.33\% & 6.67\% & 10.9\% & 13.33\%\\
\addlinespace
1 GB & 48 & $3.07\times10^8$ & 39.77\% & 41.18\% & 48.86\% & 82.35\%\\
 & 96 & $1.41\times10^8$ & 18.48\% & 15.66\% & 22.83\% & 31.33\%\\
 & 160 & $8.01\times10^7$ & 10.58\% & 8.84\% & 13.14\% & 17.69\%\\
\addlinespace
1 TB & 48 & $4.2\times10^{11}$ & 51.14\% & 65.52\% & 60.23\% & 131.03\%\\
 & 96 & $1.96\times10^{11}$ & 23.91\% & 23.08\% & 28.26\% & 46.15\%\\
 & 160 & $1.12\times10^{11}$ & 13.78\% & 12.68\% & 16.35\% & 25.35\%\\
\addlinespace
1 PB & 48 & $5.34\times10^{14}$ & 62.5\% & 100\% & 71.59\% & 200\%\\
 & 96 & $2.5\times10^{14}$ & 29.35\% & 31.51\% & 33.70\% & 63.01\%\\
 & 160 & $1.44\times10^{14}$ & 16.99\% & 16.79\% & 19.55\% & 33.58\%\\
\bottomrule
\end{tabular*}
\endgroup
\end{table}

\clearpage
\renewcommand{\refname}{Supplementary References}
\phantomsection

\end{document}